\documentclass[acmsmall,screen,nonacm]{acmart}

\usepackage{mathpartir}
\usepackage{mathtools}
\usepackage{stmaryrd}
\usepackage{tikz-cd}
\usepackage{subcaption}
\usepackage{xcolor}
\usepackage[capitalise,nameinlink]{cleveref}
\usepackage{listings}

\lstdefinelanguage{lean}{
  morekeywords={def,theorem,lemma,example,abbrev,inductive,structure,where,
    fun,let,in,by,rfl,open,namespace,end,import,variable},
  sensitive=true,
  morecomment=[l]{--},
  morecomment=[s]{/-}{-/},
  morestring=[b]",
}
\AtEndPreamble{%
  \theoremstyle{acmdefinition}%
  \crefname{example}{Example}{Examples}%
  \crefname{remark}{Remark}{Remarks}%
  \crefname{fact}{Fact}{Facts}%
  \crefname{notation}{Notation}{Notations}%
  \crefname{definition}{Definition}{Definitions}%
  \crefname{lemma}{Lemma}{Lemmas}%
  \crefname{corollary}{Corollary}{Corollaries}%
  \crefname{proposition}{Proposition}{Propositions}%
  \AtBeginEnvironment{example}{\crefalias{theorem}{example}}%
  \AtBeginEnvironment{remark}{\crefalias{theorem}{remark}}%
  \AtBeginEnvironment{fact}{\crefalias{theorem}{remark}}%
  \AtBeginEnvironment{notation}{\crefalias{theorem}{notation}}%
  \AtBeginEnvironment{definition}{\crefalias{theorem}{definition}}%
  \AtBeginEnvironment{lemma}{\crefalias{theorem}{lemma}}%
  \AtBeginEnvironment{corollary}{\crefalias{theorem}{corollary}}%
  \AtBeginEnvironment{proposition}{\crefalias{theorem}{proposition}}}

\newcommand{\Sf}[1]{\mathsf{#1}}

\newcommand{\Cal}[1]{\mathcal{#1}}

\newcommand{\fa}[1]{\forall\,{#1}.~}

\newcommand{\lam}[1]{\lambda\,{#1}.~}

\newcommand{\adjdashv}[2]{
  \ar@<#2>@{}[#1]|-*=0[@]\txt{\tiny{$\bot$}} 
}
\newcommand{\adjunction}[3]{
  \ar@<.3pc>[#1]^-{#2}
  \adjdashv{#1}{0pc}
  \ar@<-.3pc>@{<-}[#1]_-{#3}
}

\newcommand{\teq}{\mathbin{\triangleq}}

\newcommand{\EE}{\Bbb E}

\newcommand{\NN}{\Bbb N}

\newcommand{\CI}{\Cal{I}}

\newcommand{\rue}{\ar@{=}[u]}
\newcommand{\rueh}[1]{\ar@{=}[u]^-{#1}}
\newcommand{\ruem}[1]{\ar@{=}[u]_-{#1}}
\newcommand{\ruen}[1]{\ar@{=}[u]|-{#1}}

\newcommand{\ruue}{\ar@{=}[uu]}
\newcommand{\ruueh}[1]{\ar@{=}[uu]^-{#1}}
\newcommand{\ruuem}[1]{\ar@{=}[uu]_-{#1}}
\newcommand{\ruuen}[1]{\ar@{=}[uu]|-{#1}}

\newcommand{\ruuue}{\ar@{=}[uuu]}
\newcommand{\ruuueh}[1]{\ar@{=}[uuu]^-{#1}}
\newcommand{\ruuuem}[1]{\ar@{=}[uuu]_-{#1}}
\newcommand{\ruuuen}[1]{\ar@{=}[uuu]|-{#1}}

\newcommand{\rde}{\ar@{=}[d]}
\newcommand{\rdeh}[1]{\ar@{=}[d]^-{#1}}
\newcommand{\rdem}[1]{\ar@{=}[d]_-{#1}}
\newcommand{\rden}[1]{\ar@{=}[d]|-{#1}}

\newcommand{\rdde}{\ar@{=}[dd]}
\newcommand{\rddeh}[1]{\ar@{=}[dd]^-{#1}}
\newcommand{\rddem}[1]{\ar@{=}[dd]_-{#1}}
\newcommand{\rdden}[1]{\ar@{=}[dd]|-{#1}}

\newcommand{\rddde}{\ar@{=}[ddd]}
\newcommand{\rdddeh}[1]{\ar@{=}[ddd]^-{#1}}
\newcommand{\rdddem}[1]{\ar@{=}[ddd]_-{#1}}
\newcommand{\rddden}[1]{\ar@{=}[ddd]|-{#1}}

\newcommand{\rre}{\ar@{=}[r]}
\newcommand{\rreh}[1]{\ar@{=}[r]^-{#1}}
\newcommand{\rrem}[1]{\ar@{=}[r]_-{#1}}
\newcommand{\rren}[1]{\ar@{=}[r]|-{#1}}

\newcommand{\rrue}{\ar@{=}[ru]}
\newcommand{\rrueh}[1]{\ar@{=}[ru]^-{#1}}
\newcommand{\rruem}[1]{\ar@{=}[ru]_-{#1}}
\newcommand{\rruen}[1]{\ar@{=}[ru]|-{#1}}

\newcommand{\rruue}{\ar@{=}[ruu]}
\newcommand{\rruueh}[1]{\ar@{=}[ruu]^-{#1}}
\newcommand{\rruuem}[1]{\ar@{=}[ruu]_-{#1}}
\newcommand{\rruuen}[1]{\ar@{=}[ruu]|-{#1}}

\newcommand{\rruuue}{\ar@{=}[ruuu]}
\newcommand{\rruuueh}[1]{\ar@{=}[ruuu]^-{#1}}
\newcommand{\rruuuem}[1]{\ar@{=}[ruuu]_-{#1}}
\newcommand{\rruuuen}[1]{\ar@{=}[ruuu]|-{#1}}

\newcommand{\rrde}{\ar@{=}[rd]}
\newcommand{\rrdeh}[1]{\ar@{=}[rd]^-{#1}}
\newcommand{\rrdem}[1]{\ar@{=}[rd]_-{#1}}
\newcommand{\rrden}[1]{\ar@{=}[rd]|-{#1}}

\newcommand{\rrdde}{\ar@{=}[rdd]}
\newcommand{\rrddeh}[1]{\ar@{=}[rdd]^-{#1}}
\newcommand{\rrddem}[1]{\ar@{=}[rdd]_-{#1}}
\newcommand{\rrdden}[1]{\ar@{=}[rdd]|-{#1}}

\newcommand{\rrddde}{\ar@{=}[rddd]}
\newcommand{\rrdddeh}[1]{\ar@{=}[rddd]^-{#1}}
\newcommand{\rrdddem}[1]{\ar@{=}[rddd]_-{#1}}
\newcommand{\rrddden}[1]{\ar@{=}[rddd]|-{#1}}

\newcommand{\rrre}{\ar@{=}[rr]}
\newcommand{\rrreh}[1]{\ar@{=}[rr]^-{#1}}
\newcommand{\rrrem}[1]{\ar@{=}[rr]_-{#1}}
\newcommand{\rrren}[1]{\ar@{=}[rr]|-{#1}}

\newcommand{\rrrue}{\ar@{=}[rru]}
\newcommand{\rrrueh}[1]{\ar@{=}[rru]^-{#1}}
\newcommand{\rrruem}[1]{\ar@{=}[rru]_-{#1}}
\newcommand{\rrruen}[1]{\ar@{=}[rru]|-{#1}}

\newcommand{\rrruue}{\ar@{=}[rruu]}
\newcommand{\rrruueh}[1]{\ar@{=}[rruu]^-{#1}}
\newcommand{\rrruuem}[1]{\ar@{=}[rruu]_-{#1}}
\newcommand{\rrruuen}[1]{\ar@{=}[rruu]|-{#1}}

\newcommand{\rrruuue}{\ar@{=}[rruuu]}
\newcommand{\rrruuueh}[1]{\ar@{=}[rruuu]^-{#1}}
\newcommand{\rrruuuem}[1]{\ar@{=}[rruuu]_-{#1}}
\newcommand{\rrruuuen}[1]{\ar@{=}[rruuu]|-{#1}}

\newcommand{\rrrde}{\ar@{=}[rrd]}
\newcommand{\rrrdeh}[1]{\ar@{=}[rrd]^-{#1}}
\newcommand{\rrrdem}[1]{\ar@{=}[rrd]_-{#1}}
\newcommand{\rrrden}[1]{\ar@{=}[rrd]|-{#1}}

\newcommand{\rrrdde}{\ar@{=}[rrdd]}
\newcommand{\rrrddeh}[1]{\ar@{=}[rrdd]^-{#1}}
\newcommand{\rrrddem}[1]{\ar@{=}[rrdd]_-{#1}}
\newcommand{\rrrdden}[1]{\ar@{=}[rrdd]|-{#1}}

\newcommand{\rrrddde}{\ar@{=}[rrddd]}
\newcommand{\rrrdddeh}[1]{\ar@{=}[rrddd]^-{#1}}
\newcommand{\rrrdddem}[1]{\ar@{=}[rrddd]_-{#1}}
\newcommand{\rrrddden}[1]{\ar@{=}[rrddd]|-{#1}}

\newcommand{\rrrre}{\ar@{=}[rrr]}
\newcommand{\rrrreh}[1]{\ar@{=}[rrr]^-{#1}}
\newcommand{\rrrrem}[1]{\ar@{=}[rrr]_-{#1}}
\newcommand{\rrrren}[1]{\ar@{=}[rrr]|-{#1}}

\newcommand{\rrrrue}{\ar@{=}[rrru]}
\newcommand{\rrrrueh}[1]{\ar@{=}[rrru]^-{#1}}
\newcommand{\rrrruem}[1]{\ar@{=}[rrru]_-{#1}}
\newcommand{\rrrruen}[1]{\ar@{=}[rrru]|-{#1}}

\newcommand{\rrrruue}{\ar@{=}[rrruu]}
\newcommand{\rrrruueh}[1]{\ar@{=}[rrruu]^-{#1}}
\newcommand{\rrrruuem}[1]{\ar@{=}[rrruu]_-{#1}}
\newcommand{\rrrruuen}[1]{\ar@{=}[rrruu]|-{#1}}

\newcommand{\rrrruuue}{\ar@{=}[rrruuu]}
\newcommand{\rrrruuueh}[1]{\ar@{=}[rrruuu]^-{#1}}
\newcommand{\rrrruuuem}[1]{\ar@{=}[rrruuu]_-{#1}}
\newcommand{\rrrruuuen}[1]{\ar@{=}[rrruuu]|-{#1}}

\newcommand{\rrrrde}{\ar@{=}[rrrd]}
\newcommand{\rrrrdeh}[1]{\ar@{=}[rrrd]^-{#1}}
\newcommand{\rrrrdem}[1]{\ar@{=}[rrrd]_-{#1}}
\newcommand{\rrrrden}[1]{\ar@{=}[rrrd]|-{#1}}

\newcommand{\rrrrdde}{\ar@{=}[rrrdd]}
\newcommand{\rrrrddeh}[1]{\ar@{=}[rrrdd]^-{#1}}
\newcommand{\rrrrddem}[1]{\ar@{=}[rrrdd]_-{#1}}
\newcommand{\rrrrdden}[1]{\ar@{=}[rrrdd]|-{#1}}

\newcommand{\rrrrddde}{\ar@{=}[rrrddd]}
\newcommand{\rrrrdddeh}[1]{\ar@{=}[rrrddd]^-{#1}}
\newcommand{\rrrrdddem}[1]{\ar@{=}[rrrddd]_-{#1}}
\newcommand{\rrrrddden}[1]{\ar@{=}[rrrddd]|-{#1}}

\newcommand{\rle}{\ar@{=}[l]}
\newcommand{\rleh}[1]{\ar@{=}[l]^-{#1}}
\newcommand{\rlem}[1]{\ar@{=}[l]_-{#1}}
\newcommand{\rlen}[1]{\ar@{=}[l]|-{#1}}

\newcommand{\rlue}{\ar@{=}[lu]}
\newcommand{\rlueh}[1]{\ar@{=}[lu]^-{#1}}
\newcommand{\rluem}[1]{\ar@{=}[lu]_-{#1}}
\newcommand{\rluen}[1]{\ar@{=}[lu]|-{#1}}

\newcommand{\rluue}{\ar@{=}[luu]}
\newcommand{\rluueh}[1]{\ar@{=}[luu]^-{#1}}
\newcommand{\rluuem}[1]{\ar@{=}[luu]_-{#1}}
\newcommand{\rluuen}[1]{\ar@{=}[luu]|-{#1}}

\newcommand{\rluuue}{\ar@{=}[luuu]}
\newcommand{\rluuueh}[1]{\ar@{=}[luuu]^-{#1}}
\newcommand{\rluuuem}[1]{\ar@{=}[luuu]_-{#1}}
\newcommand{\rluuuen}[1]{\ar@{=}[luuu]|-{#1}}

\newcommand{\rlde}{\ar@{=}[ld]}
\newcommand{\rldeh}[1]{\ar@{=}[ld]^-{#1}}
\newcommand{\rldem}[1]{\ar@{=}[ld]_-{#1}}
\newcommand{\rlden}[1]{\ar@{=}[ld]|-{#1}}

\newcommand{\rldde}{\ar@{=}[ldd]}
\newcommand{\rlddeh}[1]{\ar@{=}[ldd]^-{#1}}
\newcommand{\rlddem}[1]{\ar@{=}[ldd]_-{#1}}
\newcommand{\rldden}[1]{\ar@{=}[ldd]|-{#1}}

\newcommand{\rlddde}{\ar@{=}[lddd]}
\newcommand{\rldddeh}[1]{\ar@{=}[lddd]^-{#1}}
\newcommand{\rldddem}[1]{\ar@{=}[lddd]_-{#1}}
\newcommand{\rlddden}[1]{\ar@{=}[lddd]|-{#1}}

\newcommand{\rlle}{\ar@{=}[ll]}
\newcommand{\rlleh}[1]{\ar@{=}[ll]^-{#1}}
\newcommand{\rllem}[1]{\ar@{=}[ll]_-{#1}}
\newcommand{\rllen}[1]{\ar@{=}[ll]|-{#1}}

\newcommand{\rllue}{\ar@{=}[llu]}
\newcommand{\rllueh}[1]{\ar@{=}[llu]^-{#1}}
\newcommand{\rlluem}[1]{\ar@{=}[llu]_-{#1}}
\newcommand{\rlluen}[1]{\ar@{=}[llu]|-{#1}}

\newcommand{\rlluue}{\ar@{=}[lluu]}
\newcommand{\rlluueh}[1]{\ar@{=}[lluu]^-{#1}}
\newcommand{\rlluuem}[1]{\ar@{=}[lluu]_-{#1}}
\newcommand{\rlluuen}[1]{\ar@{=}[lluu]|-{#1}}

\newcommand{\rlluuue}{\ar@{=}[lluuu]}
\newcommand{\rlluuueh}[1]{\ar@{=}[lluuu]^-{#1}}
\newcommand{\rlluuuem}[1]{\ar@{=}[lluuu]_-{#1}}
\newcommand{\rlluuuen}[1]{\ar@{=}[lluuu]|-{#1}}

\newcommand{\rllde}{\ar@{=}[lld]}
\newcommand{\rlldeh}[1]{\ar@{=}[lld]^-{#1}}
\newcommand{\rlldem}[1]{\ar@{=}[lld]_-{#1}}
\newcommand{\rllden}[1]{\ar@{=}[lld]|-{#1}}

\newcommand{\rlldde}{\ar@{=}[lldd]}
\newcommand{\rllddeh}[1]{\ar@{=}[lldd]^-{#1}}
\newcommand{\rllddem}[1]{\ar@{=}[lldd]_-{#1}}
\newcommand{\rlldden}[1]{\ar@{=}[lldd]|-{#1}}

\newcommand{\rllddde}{\ar@{=}[llddd]}
\newcommand{\rlldddeh}[1]{\ar@{=}[llddd]^-{#1}}
\newcommand{\rlldddem}[1]{\ar@{=}[llddd]_-{#1}}
\newcommand{\rllddden}[1]{\ar@{=}[llddd]|-{#1}}

\newcommand{\rllle}{\ar@{=}[lll]}
\newcommand{\rllleh}[1]{\ar@{=}[lll]^-{#1}}
\newcommand{\rlllem}[1]{\ar@{=}[lll]_-{#1}}
\newcommand{\rlllen}[1]{\ar@{=}[lll]|-{#1}}

\newcommand{\rlllue}{\ar@{=}[lllu]}
\newcommand{\rlllueh}[1]{\ar@{=}[lllu]^-{#1}}
\newcommand{\rllluem}[1]{\ar@{=}[lllu]_-{#1}}
\newcommand{\rllluen}[1]{\ar@{=}[lllu]|-{#1}}

\newcommand{\rllluue}{\ar@{=}[llluu]}
\newcommand{\rllluueh}[1]{\ar@{=}[llluu]^-{#1}}
\newcommand{\rllluuem}[1]{\ar@{=}[llluu]_-{#1}}
\newcommand{\rllluuen}[1]{\ar@{=}[llluu]|-{#1}}

\newcommand{\rllluuue}{\ar@{=}[llluuu]}
\newcommand{\rllluuueh}[1]{\ar@{=}[llluuu]^-{#1}}
\newcommand{\rllluuuem}[1]{\ar@{=}[llluuu]_-{#1}}
\newcommand{\rllluuuen}[1]{\ar@{=}[llluuu]|-{#1}}

\newcommand{\rlllde}{\ar@{=}[llld]}
\newcommand{\rllldeh}[1]{\ar@{=}[llld]^-{#1}}
\newcommand{\rllldem}[1]{\ar@{=}[llld]_-{#1}}
\newcommand{\rlllden}[1]{\ar@{=}[llld]|-{#1}}

\newcommand{\rllldde}{\ar@{=}[llldd]}
\newcommand{\rlllddeh}[1]{\ar@{=}[llldd]^-{#1}}
\newcommand{\rlllddem}[1]{\ar@{=}[llldd]_-{#1}}
\newcommand{\rllldden}[1]{\ar@{=}[llldd]|-{#1}}

\newcommand{\rlllddde}{\ar@{=}[lllddd]}
\newcommand{\rllldddeh}[1]{\ar@{=}[lllddd]^-{#1}}
\newcommand{\rllldddem}[1]{\ar@{=}[lllddd]_-{#1}}
\newcommand{\rlllddden}[1]{\ar@{=}[lllddd]|-{#1}}

\makeatletter
\newcommand{\ostar}{\mathbin{\mathpalette\make@circled\star}}
\newcommand{\make@circled}[2]{%
  \ooalign{$\m@th#1\smallbigcirc{#1}$\cr\hidewidth$\m@th#1#2$\hidewidth\cr}%
}
\newcommand{\smallbigcirc}[1]{%
  \vcenter{\hbox{\scalebox{0.77778}{$\m@th#1\bigcirc$}}}%
}
\makeatother

\newcommand{\aop}{\ensuremath{\text{-}}}

\newcommand{\mpcf}{\ensuremath{\lambda_\Sf{M}}}
\newcommand{\gpcf}{\ensuremath{\lambda_\Sf{G}}}
\newcommand{\pgpcf}{\ensuremath{\gpcf^{\forall}}}
\newcommand{\epcf}{\ensuremath{\lambda_\Sf{E}}}
\newcommand{\vpcf}{\ensuremath{\lambda_\Sf{V}}}

\newcommand{\gto}{\rightsquigarrow}
\newcommand{\gr}[3]{\ensuremath{#1 : #2 \gto #3}}

\newcommand{\interp}[1][]{\ensuremath{\CI\if\relax\detokenize{#1}\relax\else^{#1}\fi}}
\newcommand{\free}[1][]{\ensuremath{\Sf{Free}_{#1}}}
\newcommand{\initm}[1]{\ensuremath{\Sf{init}_{#1}}}

\newcommand{\kw}[1]{\ensuremath{\Sf{#1}}}
\newcommand{\op}[1]{\ensuremath{\Sf{#1}}}
\newcommand{\pure}{\kw{pure}}
\newcommand{\bind}{\mathbin{>\!\hspace{-3px}>\!=}}
\newcommand{\fmap}{\mathbin{<\!\hspace{-2px}\$\!\hspace{-2px}>}}

\newcommand{\mon}[2][]{\ensuremath{T^{#1}_{#2}}}
\newcommand{\ret}{\kw{ret}}

\newcommand{\bnd}[2]{\ensuremath{#1 \leftarrow #2;\,}}
\newcommand{\sq}[1]{\ensuremath{#1;\,}}

\newcommand{\fix}[1]{\ensuremath{\kw{fix}\, {#1}.\,}}

\newcommand{\ifzte}[3]{\ensuremath{\kw{ifz}~ {#1}~ \kw{then}~ {#2}~ \kw{else}~ {#3}}}

\newcommand{\erase}[1]{\ensuremath{|{#1}|}}

\newcommand{\SET}{\ensuremath{\Sf{Set}}}
\newcommand{\PROP}{\ensuremath{\Sf{Prop}}}

\usepackage{environ}
\newif\ifshowproofs
\showproofsfalse
\AtBeginDocument{\ifshowproofs\else\RenewEnviron{proof}{}\fi}

\AtBeginDocument{%
  }

\begin{document}

\title{Grade Soundness from Flexibly Graded Effect Trees}

\author{Zachery Casey}
\affiliation{%
  \institution{Boston University}
  \country{USA}}

\author{Shin-ya Katsumata}
\affiliation{%
  \institution{Kyoto Sangyo University}
  \country{Japan}}

\author{Marco Gaboardi}
\affiliation{%
  \institution{Boston University}
  \country{USA}}

\renewcommand{\shortauthors}{Casey et al.}

\begin{abstract}
  Graded monads attach a grade index to the monadic type of a computation to
  describe its computational effects. Grade soundness states that the grade of a
  computation bounds the computational effects it performs. We develop an
  operational approach to proving grade soundness in type theories with a graded
  monad. Our monadic small-step semantics runs a term to a tree of its executed
  operations. We grade the tree flexibly so that each leaf carries the grade of
  what remains to be run. The grade of the tree then bounds every trace through
  it followed by the grade of what remains at its end. We prove this bound once
  for any typed partially ordered monoid of grades. A type theory inherits the
  bound through a grade-preserving evaluation. When erasing the grades commutes
  with this evaluation, the bound also holds for the ungraded computation that
  actually runs. We instantiate the approach for a call-by-name graded monadic
  PCF with general recursion. It also yields effect soundness for a
  call-by-value type-and-effect system. Read as languages, grades contain every
  terminating trace. Typed grades can also enforce a lock order against deadlock
  or express Hoare triples. We mechanize our development in Lean~4.
\end{abstract}

\maketitle

\section{Introduction}
\label{sec:introduction}

Type-and-effect systems extend types with \emph{effect annotations}, or simply
\emph{effects}, which record \emph{computational effects} such as opening a file
or acquiring a lock \cite{moggiNotionsComputationMonads1991a,lucassenPolymorphicEffectSystems1988}. A
system satisfies \emph{effect soundness} when the effect of each term bounds the
computational effects the term actually performs. Graded monads give such
systems a semantics in which the effects become the \emph{grades} indexing a
monad \cite{wadlerMarriageEffectsMonads2003,katsumataParametricEffectMonads2014a,mycroftEffectSystemsRevisited2016a}. If a
graded monad serves as the semantics, effect soundness follows from grade
soundness: each grade bounds the computational effects of the computations it
indexes.

Effect soundness has been proved syntactically by progress and preservation.
Such proofs can be generic in the algebra of effects \cite{marinoGenericTypeandeffectSystem2009,gordonPolymorphicIterableSequential2021}. Others bound traces, either of the events a term produces \cite{skalkaTypesTraceEffects2008} or of the accesses to each resource \cite{igarashiResourceUsageAnalysis2005}. Each proof is carried out for a single type theory. \citet{katsumataParametricEffectMonads2014a} establishes grade
soundness in a categorical model by lifting an ungraded monad to a graded monad
on predicates. To support general recursion, we would need a model with
ordered structure, such as domains. We instead separate a reusable
operational trace bound from the semantics of each type theory.

\citet{dagninoMonadicTypeAndEffectSoundness2025} give type-and-effect systems a
monadic small-step semantics which relates every term to a term inside a
monad. Their monad is ungraded. Each effect is interpreted as a predicate
lifting which describes the elements of the monad whose computational effects
it allows. They show that \emph{monadic} progress and subject reduction imply
type-and-effect soundness.

We take this operational perspective to type theories with a graded monad to
prove \emph{grade} soundness. In such a type theory, only terms of monadic type
perform computational effects \cite{moggiNotionsComputationMonads1991a}. Our semantics is therefore
type-directed. We rely on a small-step \emph{function}, or step function, rather
than a relation. A non-monadic term either does not step or reduces to another
term as in a conventional deterministic semantics. A monadic term either does
not step or produces a tree of operations whose leaves are residual terms. The
paths of the tree record the operations the term performs, so a bound on the
paths is a bound on the computational effects of the term. We use intrinsically
typed syntax to index terms by their types and grades
\cite{altenkirchMonadicPresentationsLambda1999,bachpoulsenIntrinsicallytypedDefinitionalInterpreters2018}.
The result type of the step function then expresses grade preservation directly:
a term of grade $e$ produces a tree of grade $e$. Constructing this function
establishes the preservation obligation of the type theory, while the
trace-bound proof itself does not change.

We grade the tree so that each leaf carries its own \emph{remaining grade}.
These trees are the freer monad \cite{kiselyovFreerMonadsMore2015}, graded
flexibly \cite{mcdermottFlexiblyGradedMonads2022,katsumataFlexiblePresentationsGraded2022a}. Running a term
for several steps repeatedly uses the bind of this monad to replace each leaf
with the tree produced by its next step. For sequential grades, retaining the
association between each path and the remaining grade at its end can be
necessary to preserve the original bound. Giving different residual terms a
single remaining grade can lose this association and admit operation sequences
outside that bound. The predicate liftings of
\citet{dagninoMonadicTypeAndEffectSoundness2025} form a rigidly graded monad.
Their single remaining effect leaves a gap in their multi-step argument
(\Cref{sec:overview-trees,sec:related}). We show that, for each path of a flexibly graded tree, the grade of the tree bounds the word of operations along the path followed by the remaining grade at its end. We call this fact the \emph{trace bound}. It
concerns only trees, so we prove it once by a short induction.

A type theory inherits the trace bound once we supply a grade-preserving step function, ensure that value grades admit the unit, and erase its grades (\Cref{sec:trees-instances}). Without erasure, the bound concerns only the graded runs. When the step function commutes with erasure, the bound also holds for the ungraded term that actually runs. Our main example is graded
monadic PCF, a call-by-name PCF with general recursion whose monad type is
indexed by grades. Recursion only unfolds a term, so it needs no ordered
structure in the semantics. We also give a call-by-value type-and-effect system
a grade-preserving step function and an erasure so that its effect soundness
follows from the trace bound. Our proof of grade soundness thus fixes the trees
and ranges over type theories as well as grades.

We prove the trace bound for any \emph{typed} partially ordered monoid of
grades. For a term of grade $e$, every trace observed after finitely many steps,
with operation word $w$ and remaining grade $e'$,
satisfies $\kw{gr}\, w \cdot e' \le e$, where $\kw{gr}\, w$ is the grade of the
observed operations. If the trace ends in a value, then $\kw{gr}\, w \le e$, as
nothing remains to be run. With typed grades, the operation grades along every
trace compose from the input type of $e$, whether or not the trace has finished.

Models of the grade algebra give these guarantees concrete interpretations. If
grades are languages of operations, every finished trace lies in the language
of $e$. An unfinished trace is a prefix of a word of $e$ unless its
remaining grade is empty. The remaining grade may be empty for a term which
never finishes. We write grades using typed Kleene algebra expressions. Sum and
star provide grades for conditionals and loops. Comparison in the equational
theory is decidable. Typed grades make every trace follow the types of its operations. For example, a trace must open a file before reading it. Over relations between
states, a typed grade expresses a Hoare triple \cite{kozenHoareLogicKleene1999}.
From these triples we derive partial correctness for terms acting on a state.

Our contributions are:
\begin{itemize}

\item We develop an operational approach to proving grade soundness in type
  theories with a graded monad. Its core is a trace bound on flexibly graded
  effect trees over any typed partially ordered monoid of grades
  (\Cref{sec:trees}). A type theory inherits the bound through a
  grade-preserving step function and an erasure which commutes with it
  (\Cref{sec:trees-instances}).

\item We give call-by-name graded monadic PCF a type-directed operational
  semantics. We prove that its step function commutes with grade erasure, so the grade
  bound holds for ungraded terms (\Cref{sec:gpcf,sec:sound-erasure}).

\item We further instantiate the approach with call-by-value effectful PCF, whose
  effect soundness follows from its erasure. We also bound the graded runs of an extension with meta-level grade quantification. Neither needs a new trace-bound proof
  (\Cref{sec:extensions}).

\item We use typed Kleene algebra grades to obtain a locking discipline at every
  step, partial correctness from Hoare triples, and budgets which no run exceeds
  (\Cref{sec:examples}).

\item We mechanize all these results in Lean 4
  (\Cref{sec:mechanization}).
\end{itemize}


\section{Overview}
\label{sec:overview}

Our grades often capture a form of resource analysis
\cite{igarashiResourceUsageAnalysis2005}, so we rely on simple file IO for
introductory examples. We have four operations: $\op{open}$, which opens a
predetermined file; $\op{read}$, which reads the next byte of the
file; $\op{print}$, which outputs a byte to the terminal; and $\op{close}$,
which closes the file. For simplicity, a byte of $0$ marks the end
of the file.

\subsection{Metatheory}
\label{sec:bg-meta}

Throughout the paper, we work in an extensional dependent type theory with inductive families, an impredicative universe $\PROP$ of propositions, and a universe $\SET$ of types \cite{hofmannExtensionalConstructsIntensional1997}.
Our syntax is similar to that of Agda
\cite{norellPracticalProgrammingLanguage2007}. Extensionality allows us to use
equations between indices, such as $1 \cdot e = e$, without writing explicit casts. We write $\equiv$ for definitions, $\teq$ for the
definitions of example terms, and $=$ for propositional equality. Curly
braces, $\{\tau\}$, mark implicit arguments, and variables are generalized
implicitly. We use the maybe monad, $\kw{Maybe}\, A$, with
constructors $\kw{just}\, a$ and $\kw{nothing}$, and write $f \fmap x$ for
the functorial mapping of $f$ over $x$.

\subsection{Describing Traces}
\label{sec:overview-run}

We begin with terms whose monad type carries no grade. Their semantics is the
one that runs, since the grades of graded monadic PCF, \gpcf{}
(\Cref{sec:gpcf}), only restrict which terms are typed. Consider the following
terms of monadic PCF, a call-by-name PCF with a monad type (\Cref{app:mpcf}).
The term $\kw{drain}$ prints each byte of the file until its end,
while $\kw{cat}$ also opens and closes the file:
\begin{align*}
  \kw{drain} &\teq \fix{r} \bnd{x}{\op{read}} \ifzte{x}{\ret\, 0}{(\sq{\op{print}\,x} r)} \\
  \kw{cat}   &\teq \sq{\op{open}} \sq{\kw{drain}} \op{close}
\end{align*}

The terms perform their operations sequentially. A $\op{read}$ may return any
natural number, so a term can run in many ways, one for each sequence of
results. We collect these runs into a tree. Each node holds an operation and
has a child for each of its results. The leaves hold the residual terms.
Formally, the trees are the elements of the freer monad,
$\free$ \cite{kiselyovFreerMonadsMore2015}.

Since the tree collects every result of an operation, our small-step semantics
can be a function rather than a relation. We call it the \emph{step function}.
It takes a closed term of monadic type to the tree which the term steps to:
\[
  \kw{step} : (\bullet \vdash_{\Sf{M}} \mon{}\,\tau) \rightarrow
    \kw{Maybe}\,(\free\,(\bullet \vdash_{\Sf{M}} \mon{}\,\tau))
\]
We use $\bullet$ for the empty context, so $\bullet \vdash_{\Sf{M}} \mon{}\,\tau$
is a closed term of type $\mon{}\,\tau$. The step function returns $\kw{nothing}$
when the term does not step, for example because it is a value. We adapt the monadic small-step semantics
of \citet{dagninoMonadicTypeAndEffectSoundness2025} to the freer monad.

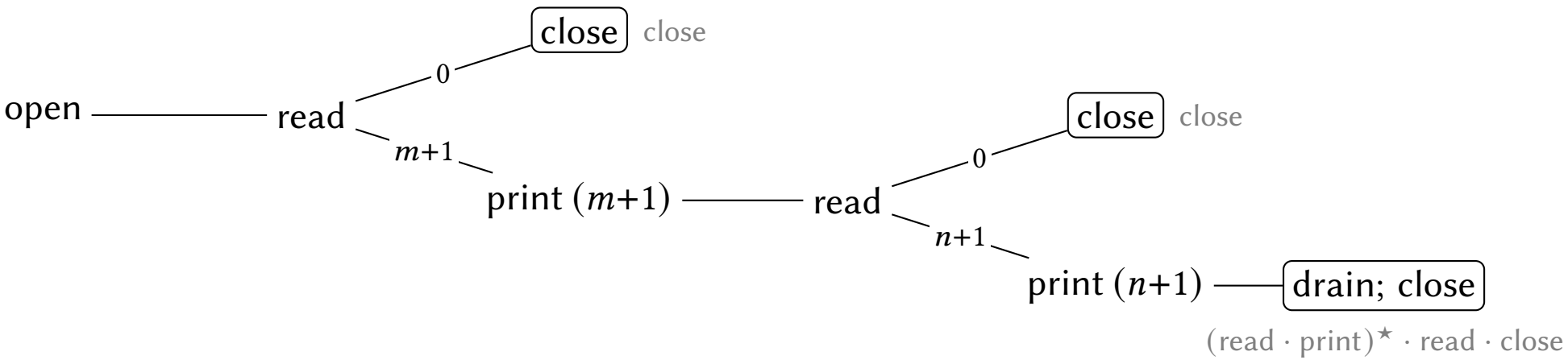
\begin{figure}[t]
\centering
\begin{tikzpicture}[
    grow=right,
    every node/.style={font=\small},
    op/.style={inner sep=2pt},
    lf/.style={draw, rounded corners=2pt, inner sep=2pt},
    gr/.style={font=\scriptsize, text=gray},
    ans/.style={font=\scriptsize, fill=white, inner sep=1pt},
    level distance=22mm,
    sibling distance=14mm]
  \node[op] {$\op{open}$}
    child {node[op] {$\op{read}$}
      child {node[op] {$\op{print}\,(m{+}1)$}
        child {node[op] {$\op{read}$}
          child {node[op] {$\op{print}\,(n{+}1)$}
            child {node[lf] (l3) {$\sq{\kw{drain}} \op{close}$}}
            edge from parent node[ans] {$n{+}1$}}
          child {node[lf] (l2) {$\op{close}$}
            edge from parent node[ans] {$0$}}
        }
        edge from parent node[ans] {$m{+}1$}}
      child {node[lf] (l1) {$\op{close}$}
        edge from parent node[ans] {$0$}}
    };
  \node[gr, anchor=west] at (l1.east) {$\op{close}$};
  \node[gr, anchor=west] at (l2.east) {$\op{close}$};
  \node[gr, anchor=north] at (l3.south) {$(\op{read}\cdot\op{print})^{\star}\cdot\op{read}\cdot\op{close}$};
\end{tikzpicture}
\caption{The tree of $\kw{cat}$ with each path run for a few steps. Each node is an operation
  applied to its argument. Edges are labeled by results. An operation whose result is unused has a single unlabeled edge. The boxed leaves are the residual terms. Their remaining grades
  (\Cref{sec:overview-trees}) are in gray.}
\label{fig:overview-tree}
\end{figure}

To run a term for another step, we replace each leaf of its tree by the tree
which that leaf steps to. Replacing leaves is the bind of the freer monad. The
tree of $M$ after $n$ steps is then
\[
  \interp[0]_{\Sf{M}}\, M \equiv \kw{leaf}\, M \qquad
  \interp[n+1]_{\Sf{M}}\, M \equiv \interp[n]_{\Sf{M}}\, M \bind \kw{step}^{+}
\]
where $\kw{step}^{+}$ leaves a term which does not step where it is. Run on an
endless file, $\kw{drain}$ reads and prints forever, so we observe a term after
finitely many steps. Recursion only unfolds a term along the way. Since we take
no limits, the trees need no order. \Cref{fig:overview-tree} shows the tree
of $\kw{cat}$ with each path run for a few steps. Some paths have run further
than others.

The operations a term performs are read off the paths of its tree. A path from
the root to a leaf is a (partial) \emph{trace}, pairing the word of operations
along it with the term at the leaf. In \Cref{fig:overview-tree}, the
word $\op{open}\cdot\op{read}\cdot\op{print}\cdot\op{read}\cdot\op{print}$ leads to the
leaf $\sq{\kw{drain}}\op{close}$. A trace has finished when its leaf is a value.
Otherwise, its word is a prefix of what the term may go on to do.

\subsection{Grades in Types}
\label{sec:overview-surface}
\label{sec:overview-capture}

We want a grade for $\kw{cat}$ which bounds the operations it performs on any
run. On every run, it opens the file, reads and prints some number of bytes,
reads the end of the file, and closes it. Since each run spells a word of
operations, a grade can be a set of words, a \emph{language}. The grade of a
term contains the word of every run which finishes. Trace
effects \cite{skalkaTypesTraceEffects2008} also bound the events of a term by a
set of words. Resource usage analysis \cite{igarashiResourceUsageAnalysis2005}
does so for the accesses to each resource. A larger language is a looser bound, so grades are ordered by inclusion.
Concatenation, $e_1 \cdot e_2$, describes running one term after another. Its unit, $1$,
contains only the empty word. Union, $e_1 + e_2$, collects the branches of a
conditional. The star, $e^{\star}$, repeats the body of a loop. An
operation $o$ has the grade $\kw{gr}\, o = \{o\}$. As a result, the grade
of $\kw{cat}$ is
\[ \op{open}\cdot(\op{read}\cdot\op{print})^{\star}\cdot\op{read}\cdot\op{close} \]

Graded monadic PCF, \gpcf{} (\Cref{sec:gpcf}), writes such a grade in the monad
type, $\mon{e}\,\tau$. Its typing follows the familiar rules of graded
monads \cite{katsumataParametricEffectMonads2014a}. An operation $o$ has the grade $\kw{gr}\, o$,
while $\ret$ has the grade $1$. A bind sequences the grades of its parts. A
coercion weakens a grade. A fixpoint assumes an invariant $r$ for its recursive
call. Its body must stay below $r$. For our example, we have
\[
  \kw{drain} : \mon{(\op{read}\cdot\op{print})^{\star}\cdot\op{read}}\,\kw{nat}
  \qquad
  \kw{cat} : \mon{\op{open}\cdot(\op{read}\cdot\op{print})^{\star}\cdot\op{read}\cdot\op{close}}\,\kw{nat}
\]
The body of $\kw{drain}$ reads, then either returns or prints and loops, so it
has the grade $\op{read}\cdot(1 + \op{print}\cdot r)$. By the laws of Kleene
algebra, this grade equals $r = (\op{read}\cdot\op{print})^{\star}\cdot\op{read}$.

A language only describes what a term performs. No grade should describe the
term $\sq{\op{close}}\op{read}$, which reads the file after closing it. To rule
it out, we give each grade an input and an output type. For the file, these
types record whether it is open:
\[
  \op{open} : \mathit{Closed} \gto \mathit{Open}
  \qquad
  \op{read},\, \op{print} : \mathit{Open} \gto \mathit{Open}
  \qquad
  \op{close} : \mathit{Open} \gto \mathit{Closed}
\]
We give $\op{print}$ the type $\mathit{Open} \gto \mathit{Open}$ since our terms
only print while the file is open. Two grades sequence only when the output
type of the first is the input type of the second. After $\op{close}$, the file is $\mathit{Closed}$, while $\op{read}$ expects it $\mathit{Open}$. The
term $\sq{\op{close}}\op{read}$ therefore has no grade, so it cannot be typed.
The invariant $r$ of $\kw{drain}$ has the type $\mathit{Open} \gto \mathit{Open}$,
as its body starts and ends with the file open.

We derive the intuition for typed grades from the traces of the freer monad. A
trace of typed operations is a word whose operations compose. Each operation
starts at the type where the previous one ends. Sets of such words from one type
to another form a typed Kleene algebra \cite{kozenTypedKleeneAlgebra1998} under
concatenation, union, and star. The traces thus lead us to consider a typed
Kleene algebra on our grades. Category-graded monads also provide typed grades,
whose types are the objects of a category and whose grades are its
morphisms \cite{orchardUnifyingGradedParameterised2020a,sanadaCategoryGradedAlgebraicTheories2023}
(\Cref{sec:related}).

Our results, however, need only the sequencing, unit, and order of grades. They
hold for every typed partially ordered monoid, or typed pomonoid, $\EE$ of
grades (\Cref{def:pomonoid}). Union and star give grades to conditionals and
loops (\Cref{sec:gpcf}). Comparing regular expressions modulo typed Kleene
algebra is decidable \cite{kozenCompletenessTheoremKleene1994a,pousUntypingTypedAlgebras2012}. An
inequation shown this way holds in every model, so a type checker can compare
grades by their expressions.

\subsection{Grading Trees}
\label{sec:overview-trees}

We now have a semantics which runs a term to a tree and a grade which describes
the term. Grade soundness connects the two. For $\kw{cat}$, grade soundness states that the grade of $\kw{cat}$ allows every trace of its tree after any number of steps. We
prove it the way type soundness is usually proved. A step preserves the type of
a term, so the type holds after any number of steps. We want each step to
preserve the grade of a term as well. A step of a monadic term, however,
produces a tree rather than a term. To say that a step preserves the
grade $e$, we must give the tree itself the grade $e$. We therefore grade the freer
monad as well.

The grade of a tree has two jobs. It must be preserved when the leaves of the
tree take further steps. The tree of $\kw{cat}$ then keeps the grade
of $\kw{cat}$ after any number of steps. The grade must also bound the traces of the tree. A node for $o$
should have the grade of $o$ followed by the grade of its children. The
question is which grade a leaf has.

\paragraph{Rigid grading of trees.}
A graded monad gives one grade to all leaves of a tree \cite{katsumataParametricEffectMonads2014a}. One
grade is enough for a term which has finished, as the leaves of its tree are values
which perform no more operations. After a few steps, however, the leaves may be
residual terms whose remaining work differs from leaf to leaf. In \Cref{fig:overview-tree}, the leaf reached by $\op{open}\cdot\op{read}$
has only $\op{close}$ left to do, while the leaf reached
by $\op{open}\cdot\op{read}\cdot\op{print}\cdot\op{read}\cdot\op{print}$ may loop
again.

A single grade for both leaves is too loose to keep the grade of $\kw{cat}$.
Suppose that $e_1$ bounds the words of all paths, while a single grade $e_2$
bounds every leaf. The word $\op{open}\cdot\op{read}$ lies in $e_1$. The
looping leaf may perform $\op{read}\cdot\op{close}$, so this word lies
in $e_2$. Since paths precede leaves, the grade of the tree
contains $e_1 \cdot e_2$. It therefore
admits $\op{open}\cdot\op{read}\cdot\op{read}\cdot\op{close}$, which $\kw{cat}$
can never perform. Preservation fails after a few steps.

A grading which gives all leaves a single grade is called \emph{rigid}
\cite{mcdermottFlexiblyGradedMonads2022}. The predicate liftings
of \citet{dagninoMonadicTypeAndEffectSoundness2025} are rigid in this sense. For
sequential effects in a branching monad, their single remaining effect leaves a
gap in their multi-step argument (\Cref{sec:related}).

\paragraph{Flexible grading of trees.}
Instead, each leaf keeps the grade of its own residual term. We call it
the \emph{remaining grade} of the leaf. A leaf with the remaining grade $e'$ is
a tree of grade $e'$. A node for $o$ whose children have the grade $e$ has the
grade $\kw{gr}\, o \cdot e$. A tree of grade $e_1$ has every
grade $e_2 \ge e_1$. Under these rules, each leaf of \Cref{fig:overview-tree} keeps the remaining
grade shown in gray. The whole tree still has the grade of $\kw{cat}$. Monads
graded in this way are \emph{flexibly graded}
\cite{mcdermottFlexiblyGradedMonads2022,katsumataFlexiblePresentationsGraded2022a}. We
write $\free^{\EE}$ for the freer monad graded flexibly by $\EE$
(\Cref{sec:trees}). Its bind replaces each leaf by a tree graded from the
remaining grade of that leaf. We show in \Cref{sec:overview-sound} that the grade of the tree
is then preserved. The central observation of this paper is that the grade of a tree bounds its traces.
\begin{quote}
  \textbf{Trace bound} (\Cref{gpcf:trace-bound}).
  \emph{If a tree of grade $e$ has a path with the word
  $w = o_1 \cdots o_k$ to a leaf of remaining grade $e'$, then
  $\kw{gr}\, o_1 \cdots \kw{gr}\, o_k \cdot e' \le e$.}
\end{quote}
The proof is a short induction on the tree. It does not depend on any type
theory (\Cref{sec:trees}).

For our example, the leaf reached
by $w = \op{open}\cdot\op{read}\cdot\op{print}\cdot\op{read}\cdot\op{print}$ has
the remaining grade $e' = (\op{read}\cdot\op{print})^{\star}\cdot\op{read}\cdot\op{close}$.
The language $\{w\} \cdot e'$ is contained in the grade $e$ of $\kw{cat}$. For
language grades, the trace bound says that the word of a trace, followed by any
word of its remaining grade, is a word of $e$. A finished trace ends in a value,
whose remaining grade contains the empty word. The word of the trace therefore
lies in $e$. An unfinished trace is a prefix of a word of $e$ unless its remaining grade is empty. The remaining grade may be empty for a loop which never terminates. With
typed grades, the trace bound also says that the grades along every trace
compose from the input type of $e$. Every trace of a tree
graded $\mathit{Closed} \gto \mathit{Closed}$, finished or not, therefore
follows the protocol of the file from its start.

\subsection{Grade Soundness}
\label{sec:overview-sound}

Preserving the grade as a term steps falls to the type theory. We present \gpcf{} as
intrinsically typed syntax, in which each term is indexed by its
type \cite{bachpoulsenIntrinsicallytypedDefinitionalInterpreters2018}. A
monadic term thus carries its grade. The step function can then depend on the
type of a term. A term of non-monadic type steps to a term in the
conventional way. A term of monadic type steps to a graded tree:
\[
  \kw{step} : (\bullet \vdash \mon{e}\,\tau) \rightarrow
    \kw{Maybe}\,(\free[e]^{\EE}\,(\lam{e'} \bullet \vdash \mon{e'}\,\tau))
\]
The grade $e$ of the term becomes the grade of its tree. The leaves are monadic
terms graded by their remaining grades. Different leaves may have different
remaining grades. The type of $\kw{step}$ therefore says that a step keeps the grade of the term. We call a step function of this kind \emph{grade-preserving}
(\Cref{def:grade-step}). Defining one for \gpcf{} proves preservation. Running
an operation $o$ moves its grade $\kw{gr}\, o$ from the term into a node of the
tree.

Running for $n$ steps uses the flexibly graded bind of $\free^{\EE}$ in place
of the bind of $\free$:
\[
  \interp[n+1]{}\, M \equiv \interp[n]{}\, M \bind \kw{step}^{+}
\]
A rigidly graded bind would need every leaf at one grade. The flexibly graded
bind lets each leaf step from its own remaining grade. The tree of $M$ after any
number of steps thus keeps the grade $e$, so the trace bound applies to it
(\Cref{cor:grade-step}).

The tree $\interp[n]{}\, M$ comes from the step function of \gpcf{}. Grade
soundness, however, concerns the ungraded term which actually runs. A bound on
the trees of \gpcf{} alone says too little. A function which never steps a term
is also grade-preserving, so its trees are trivially bounded. We therefore relate the step functions of \gpcf{} and monadic PCF by erasure. Erasing the grades of $M$ gives a
term $\erase{M}$ of monadic PCF. Erasing the grades of a graded tree gives a
tree of the freer monad. Since the grades of \gpcf{} only restrict typing, its
step function erases to that of monadic PCF. Running a term therefore commutes
with erasure (\Cref{sec:sound-erasure}):
\[
  \erase{\interp[n]{}\, M} = \interp[n]_{\Sf{M}}\, \erase{M}
\]
\begin{quote}
  \textbf{Grade soundness} (\Cref{thm:grade-sound}).
  \emph{If $M$ has the grade $e$, then every trace of $\erase{M}$ after $n$
  steps, with the word $w$, ends at the erasure of a leaf of remaining
  grade $e'$ such that $\kw{gr}\, w \cdot e' \le e$.}
\end{quote}
For our example, every finished trace of $\kw{cat}$ lies
in $\op{open}\cdot(\op{read}\cdot\op{print})^{\star}\cdot\op{read}\cdot\op{close}$.
No trace, finished or not, reads the file while it is closed. Since the theorem holds for every $n$, it also covers every prefix of a run which never stops, such
as $\kw{drain}$ on an endless file.

Only three parts of this argument depend on the type theory: the
grade-preserving step function, the grades of values, and the erasure. The trace
bound does not. \Cref{sec:trees}
defines the graded trees and proves the trace bound. \Cref{sec:trees-instances}
turns the argument of this section into a recipe for grade
soundness. \Cref{sec:gpcf,sec:sound-erasure} follow the recipe for \gpcf{}.
Effectful PCF, a call-by-value type-and-effect system, takes its effects as
grades, so the recipe also yields its effect soundness (\Cref{sec:ext-eff}). The extension with grade quantification (\Cref{sec:ext-poly}) has no erasure, so its grades bound only its graded runs (\Cref{cor:grade-step}).

The examples of \Cref{sec:examples} show how directly grade soundness yields
further correctness results. They continue the reading of grades
in \Cref{sec:overview-surface}. The freer monad gives us the words of operations
along every trace for free. Sets of these words, read as typed languages, lead to typed Kleene algebra. Each example chooses a typed Kleene algebra of grades and gives
each operation its grade. Languages typed by the sets of held locks enforce lock
levels against deadlock. Relations typed by predicates on the state express Hoare triples. From these triples we derive partial correctness. Languages typed by
budgets bound the cost of every run, finished or not.



\section{Trees and Traces}
\label{sec:trees}

We now define our trees and prove the trace bound. Only the grades obey the laws of an algebraic theory. We disregard the laws of every other construction, so we read our monads, graded types, and trees as programs. We write these programs in the syntax of
\Cref{sec:bg-meta}, where equations between grades hold without casts.

\subsection{Freer Trees}
\label{sec:trees-free}
\label{sec:trees-graded}
\label{sec:bg-graded}

We assume a collection of operations $\kw{O}$ without equations
\cite{plotkinComputationalEffectsOperations2004}, each of which takes and
returns a natural number for uniformity. A tree of the freer monad
\cite{kiselyovFreerMonadsMore2015} has a node for each operation. A node holds
the argument of its operation and has a child for each result the environment
may return. A trace of a tree is a path through it, recorded as the word of
operations along the path and the leaf at its end.
\begin{definition}[Freer Monad and Traces] \label{mpcf:freer} \label{def:traces}
\[
\begin{array}[t]{@{}l@{}}
  \kw{data}\ \free\, (A : \SET) : \SET\ \kw{where} \\
  \quad \kw{leaf} : A \rightarrow \free\, A \\
  \quad \kw{node} : \kw{O} \rightarrow \NN \rightarrow (\NN \rightarrow \free\, A) \rightarrow \free\, A
\end{array}
\quad
\begin{array}[t]{@{}l@{}}
  \kw{data}\ \kw{Tr} : \free\, A \rightarrow \kw{List}\, \kw{O} \rightarrow A \rightarrow \PROP\ \kw{where} \\
  \quad \kw{leafTr} : \kw{Tr}\, (\kw{leaf}\, a)\, \varepsilon\, a \\
  \quad \kw{nodeTr} : \kw{Tr}\, (k\, m)\, w\, a \rightarrow \kw{Tr}\, (\kw{node}\, o\, n\, k)\, (o {::} w)\, a
\end{array}
\]
\end{definition}
Here $\varepsilon$ is the empty word. We write $(w,\, a) \in \kw{Tr}\, t$ for $\kw{Tr}\, t\, w\, a$. The unit of $\free$ is $\kw{leaf}$, while its bind substitutes at the leaves. Given an implementation
$\kw{run}^{\kw{T}}_o : \NN \rightarrow \kw{T}\, \NN$ of each operation in a
monad $\kw{T}$, a tree runs in $\kw{T}$ by
\[
  \initm{\kw{T}}\, (\kw{leaf}\, a) \equiv \pure_{\kw{T}}\, a \qquad
  \initm{\kw{T}}\, (\kw{node}\, o\, n\, k) \equiv \kw{run}^{\kw{T}}_o\, n \bind_{\kw{T}} \lam{m} \initm{\kw{T}}\, (k\, m)
\]
Running a tree in the non-deterministic writer monad, which writes the name of
each operation and returns every result, gives its traces. Traces forget the
branching of the tree and the arguments of its operations. The grade of an
operation does not depend on its argument, so we need not keep the arguments.

We grade trees by a typed pomonoid. As in typed Kleene algebra
\cite{kozenTypedKleeneAlgebra1998}, each grade has an input and an output type so that two grades sequence only when the output of the first is the input of
the second.
\begin{definition}[Typed Partially Ordered Monoid] \label{def:pomonoid} \label{sec:bg-grades}
  A \emph{typed pomonoid} on a type $\EE$ of grade types has the operators on the left, subject to the laws on the right. Each $\leq$ is a partial order.
\[
\begin{array}[t]{@{}l@{}}
  (\gto) : \EE \rightarrow \EE \rightarrow \SET \\
  (\leq) : (\kappa_1 \gto \kappa_2) \rightarrow (\kappa_1 \gto \kappa_2) \rightarrow \PROP \\
  (\cdot) : (\kappa_1 \gto \kappa_2) \rightarrow (\kappa_2 \gto \kappa_3) \rightarrow (\kappa_1 \gto \kappa_3) \\
  1 : \kappa \gto \kappa
\end{array}
\qquad
\begin{array}[t]{@{}l@{}}
  \kw{assoc} : (e_1 \cdot e_2) \cdot e_3 = e_1 \cdot (e_2 \cdot e_3) \\
  \kw{unit} : 1 \cdot e = e = e \cdot 1 \\
  \kw{monoL} : e_1 \leq e_2 \rightarrow e \cdot e_1 \leq e \cdot e_2 \\
  \kw{monoR} : e_1 \leq e_2 \rightarrow e_1 \cdot e \leq e_2 \cdot e
\end{array}
\]
\end{definition}
We call the elements of $\kappa_1 \gto \kappa_2$ \emph{grades}. A typed Kleene
algebra adds a zero $0$, a union $e_1 + e_2$, and a star $e^{\star}$ for $e : \kappa \gto
\kappa$, so it is a typed pomonoid once we forget them.

The grade of a node should be the grade of its operation followed by the grade
of its children. As we saw in \Cref{sec:overview-trees}, each leaf needs its own
grade. Flexibly graded monads
\cite{mcdermottFlexiblyGradedMonads2022,katsumataFlexiblePresentationsGraded2022a} give each leaf its own grade, as they act on \emph{graded types}.
\begin{definition}[Graded Types and Flexibly Graded Monads] \label{def:gradedtype} \label{def:flexmonad}
\[
\begin{array}[t]{@{}l@{}}
  \kw{class}\ \kw{Graded}\, (P : \fa{\{\kappa_1\, \kappa_2\}} \\
  \qquad\qquad (\kappa_1 \gto \kappa_2) \rightarrow \SET)\ \kw{where} \\
  \quad \kw{coerce} : e_1 \leq e_2 \rightarrow P\, e_1 \rightarrow P\, e_2
\end{array}
\qquad
\begin{array}[t]{@{}l@{}}
  \kw{class}\ \kw{FlexMonad}\, (\mathbb{T} : \SET^{\EE} \rightarrow \SET^{\EE})\ \kw{where} \\
  \quad \pure : P\, e \rightarrow \mathbb{T}_e\, P \\
  \quad (\bind) : \mathbb{T}_{e_1}\, P \rightarrow (\fa{\{e'\}} P\, e' \rightarrow \mathbb{T}_{e' \cdot e_2}\, Q) \\
  \qquad\qquad {} \rightarrow \mathbb{T}_{e_1 \cdot e_2}\, Q
\end{array}
\]
We write $\SET^{\EE}$ for the graded types. In $\bind$, the grades are
$e_1 : \kappa_1 \gto \kappa_2$, $e_2 : \kappa_2 \gto \kappa_3$, and $e' : \kappa' \gto \kappa_2$.
\end{definition}
We call $\pure$ and $\bind$ the \emph{flexible unit} and the \emph{flexibly
graded bind}. In a rigidly graded monad, the continuation of bind has the
single grade $e_2$. In a flexibly graded monad, it accepts a value of any grade
$e'$ and returns an element of $\mathbb{T}$ of grade $e' \cdot e_2$.

We grade the freer monad flexibly. Each operation $o$ has a grade
$\kw{gr}\, o : \kw{in}\, o \gto \kw{out}\, o$, which its node contributes.
\begin{definition}[Flexibly Graded Freer Monad] \label{gpcf:freer}
\[
\begin{array}[t]{@{}l@{}}
  \kw{data}\ \free^{\EE}\, (P : \SET^{\EE}) : \SET^{\EE}\ \kw{where} \\
  \quad \kw{leaf} : P\, e \rightarrow \free[e]^{\EE}\, P \\
  \quad \kw{node} : (o : \kw{O}) \rightarrow \NN \rightarrow (\NN \rightarrow \free[e]^{\EE}\, P) \\
  \qquad\qquad {} \rightarrow \free[\kw{gr}\, o \cdot e]^{\EE}\, P \\
  \quad \kw{coerce} : e_1 \leq e_2 \rightarrow \free[e_1]^{\EE}\, P \rightarrow \free[e_2]^{\EE}\, P
\end{array}
\qquad
\begin{array}[t]{@{}l@{}}
  \kw{instance}\ \kw{FlexMonad}\, \free^{\EE}\ \kw{where} \\
  \quad \pure \equiv \kw{leaf} \\
  \quad \kw{leaf}\, p \bind k \equiv k\, p \\
  \quad \kw{node}\, o\, n\, c \bind k \equiv \kw{node}\, o\, n\, (\lam{m} c\, m \bind k) \\
  \quad \kw{coerce}_h\, t \bind k \equiv \kw{coerce}_{\kw{monoR}\, h}\, (t \bind k)
\end{array}
\]
\end{definition}
The constructor $\kw{coerce}$ makes $\free^{\EE}\, P$ a graded type. The clause
for $\kw{node}$ uses
associativity,
$(\kw{gr}\, o \cdot e) \cdot e_2 = \kw{gr}\, o \cdot (e \cdot e_2)$. We call the grade
$e'$ of a leaf $p : P\, e'$ its \emph{remaining grade}, as it bounds what
remains to be run at that leaf.

\subsection{Grades and Traces}
\label{sec:trees-traces}

Traces are defined on ungraded trees. A graded tree has traces through its
\emph{erasure}, which forgets every grade and removes the coercions.
\begin{definition}[Erasure of Trees] \label{def:erase-tree}
  For $f : \fa{\{e\}} P\, e \rightarrow A$,
  \[
  \begin{array}[t]{@{}l@{}}
    \erase{\aop}_f : \free[e]^{\EE}\, P \rightarrow \free\, A \\
    \erase{\kw{leaf}\, p}_f \equiv \kw{leaf}\, (f\, p) \qquad \erase{\kw{node}\, o\, n\, k}_f \equiv \kw{node}\, o\, n\, (\lam{m} \erase{k\, m}_f) \qquad \erase{\kw{coerce}_{h}\, t}_f \equiv \erase{t}_f
  \end{array}
  \]
  We write $\erase{\aop}$ when $f$ is clear from context.
\end{definition}

Erasure respects the monadic structure, sending substitution at the leaves of
$\free^{\EE}$ to substitution at the leaves of $\free$.
\begin{lemma}[Erasure of Bind] \label{lem:erase-bind}
  Let $f : \fa{\{e\}} P\, e \rightarrow A$, $g : \fa{\{e\}} Q\, e \rightarrow B$, $t : \kw{Free}^{\EE}_{e_1}\, P$, and $k : \fa{\{e'\}} P\, e' \rightarrow \kw{Free}^{\EE}_{e' \cdot e_2}\, Q$. If $k' : A \rightarrow \kw{Free}\, B$ is such that $\erase{k\, p}_g = k'\, (f\, p)$ for every $p$, then $\erase{t \bind k}_g = \erase{t}_f \bind k'$.
\end{lemma}
\begin{proof}
  By induction on $t$.
\end{proof}

A trace records a word of operations, $w = o_1 \cdots o_k$. We write $\kw{gr}\, w$ for the sequence of the grades of its operations:
  \[ \kw{gr}\, w \equiv \kw{gr}\, o_1 \cdot\, \cdots\, \cdot \kw{gr}\, o_k \]
Since our grades are typed, $\kw{gr}\, w$ is only defined when the grades compose, that is, when $\kw{out}\, o_i = \kw{in}\, o_{i+1}$. We then say that $w$ \emph{composes} from $\kw{in}\, o_1$. Its grade has the type $\kw{in}\, o_1 \gto \kw{out}\, o_k$. The empty word composes from every $\kappa$ with $\kw{gr}\, \varepsilon = 1_\kappa$.

\begin{theorem}[Trace Bound] \label{gpcf:trace-bound}
  Let $f : \fa{\{e\}} P\, e \rightarrow A$ and $t : \free[e]^{\EE}\, P$ with $\gr{e}{\kappa_1}{\kappa_2}$. For every $(w,\, a) \in \kw{Tr}\, \erase{t}_f$, the word $w$ composes from $\kappa_1$ with $\kw{gr}\, w : \kappa_1 \gto \kappa'$. Moreover, a path of $t$ with the word $w$ ends at a leaf $p : P\, e'$ such that $a = f\, p$, $\gr{e'}{\kappa'}{\kappa_2}$, and
  \[ \kw{gr}\, w \cdot e' \le_{\kappa_1,\kappa_2} e \]
\end{theorem}
\begin{proof}
  By induction on $t$. For $\kw{leaf}\, p$, the word is empty and we take $e' = e$. For $\kw{node}\, o\, n\, k$, of grade $\kw{gr}\, o \cdot e_2$, a trace is $o {::} w'$ for a trace $(w',\, a)$ of some $\erase{k\, m}$. By induction, $w'$ composes from $\kw{out}\, o$ with $\kw{gr}\, w' \cdot e' \le e_2$. Sequencing respects the order by $\kw{monoL}$, so $\kw{gr}\, o \cdot \kw{gr}\, w' \cdot e' \le \kw{gr}\, o \cdot e_2$. For $\kw{coerce}_h\, t$, with $h : e_1 \le e_2$, induction gives a bound by $e_1$, hence by $e_2$.
\end{proof}

The grade $e'$ is the remaining grade of the leaf at the end of the trace. The
proof has one case for each constructor of $\free^{\EE}$. A node and a trace
both take an operation off the front of their index, so the node case is a
single use of $\kw{monoL}$. The theorem holds of any tree, however it was
produced.

When nothing remains to be run, the bound covers the whole trace. Our soundness results use the trace bound in a packaged form. The packaged form erases each leaf $L : P\, e'$ to the pair of its remaining grade and itself. We write $(w,\, \langle e', L \rangle) \in \kw{Tr}\, \erase{t}$ for the resulting
traces of $t$.
\begin{corollary}[Bound on Graded Trees] \label{thm:tree-sound}
  Let $P : \SET^{\EE}$ and $t : \free[e]^{\EE}\, P$ with $\gr{e}{\kappa_1}{\kappa_2}$. For every trace $(w,\, \langle e', L \rangle) \in \kw{Tr}\, \erase{t}$,
  \begin{itemize}
    \item the word $w$ composes from $\kappa_1$ with $\kw{gr}\, w \cdot e' \le_{\kappa_1,\kappa_2} e$, where $\gr{\kw{gr}\, w}{\kappa_1}{\kappa'}$ and $\gr{e'}{\kappa'}{\kappa_2}$ for some $\kappa'$;
    \item if $\kappa' = \kappa_2$ and $1_{\kappa_2} \le e'$, then $\kw{gr}\, w \le_{\kappa_1,\kappa_2} e$.
  \end{itemize}
\end{corollary}
The premise $1 \le e'$ of the second item says that what remains may stop
without performing an operation. In particular, we use it for every trace
ending in a value.

\begin{example}[Regular Languages of Operations] \label{ex:trees-lang}
  We take a single grade type and the regular languages over $\kw{O}$ as grades. The grade of an operation is the language $\kw{gr}\, o = \{o\}$ of its one-letter word. Hence $\kw{gr}\, w = \{w\}$. The first item of
  \Cref{thm:tree-sound} then says that $\{w\} \cdot e' \subseteq e$, so the remaining grade
  is contained in the derivative of $e$ by $w$, the
  language $w^{-1} e = \{ v \mid w v \in e \}$
  \cite{brzozowskiDerivativesRegularExpressions1964}. What remains to be run can
  only perform words which may still follow $w$. When the remaining grade
  contains the empty word, as for a trace ending in a value, the second item
  says that $w \in e$. The grade thus contains the word of every finished trace, so that, read as a regular expression, it bounds what the tree performs.
  When the remaining grade is empty, as it may be for a term which never
  finishes, the first item places no constraint on $w$.
\end{example}

\section{A Recipe for Grade Soundness}
\label{sec:trees-instances}

The trace bound concerns trees alone. A type theory obtains grade soundness from
it with four ingredients, which the rest of this section defines.
\begin{enumerate}
\item \emph{Graded terms}: an $\EE$-graded type $P$ of the closed terms which carry a grade. In \gpcf{}, these are the terms of monadic type (\Cref{sec:gpcf}). Other terms may step as well, but they perform no operations. In \epcf{}, every term carries an effect, which serves as its grade (\Cref{sec:ext-eff}).
\item \emph{A grade-preserving step
    function}, $\kw{step} : P\, e \rightarrow \kw{Maybe}\, (\free[e]^{\EE}\, P)$
  (\Cref{def:grade-step}). The grade is \emph{preserved} because it is carried
  from $P$ onto $\free[e]^{\EE}$ unchanged.
\item \emph{Values which may stop}: the grade of every value lies above $1$.
\item \emph{An erasure} to an ungraded step function, which agrees with
  $\kw{step}$ step for step (\Cref{def:step-erase}).
\end{enumerate}
Grade soundness is then \Cref{thm:grade-sound}. The trace bound needs no new proof.

\begin{definition}[Grade-Preserving Step Function] \label{def:grade-step}
  Let $P : \SET^{\EE}$ be an $\EE$-graded type of closed terms, some of which are \emph{values}, such that every value $V : P\, e'$ has $\gr{e'}{\kappa}{\kappa}$ and $1_{\kappa} \le e'$ for some $\kappa$. A \emph{grade-preserving step function} for $P$ is a function
  \[ \kw{step} : P\, e \rightarrow \kw{Maybe}\, (\free[e]^{\EE}\, P) \]
\end{definition}

The step function returns $\kw{nothing}$ for a term which does not step. Otherwise, a term of grade $e$ steps to a tree of grade $e$ whose leaves are terms graded by their remaining grades.

A grade-preserving step function determines how a term runs for $n$ steps. The total function $\kw{step}^{+}$ leaves a term which does not step where it is. It is given by $\kw{step}^{+}\, M \equiv t$ if $\kw{step}\, M = \kw{just}\, t$ and $\kw{step}^{+}\, M \equiv \pure\, M$ otherwise. The run starts from the tree whose only leaf is $M$. Each round replaces every leaf by the tree it steps to.
\begin{definition}[Running for $n$ Steps] \label{def:run}
  The tree of $M : P\, e$ after $n$ steps, $\interp[n]{}\, M : \free[e]^{\EE}\, P$, is given by
  \[ \interp[0]{}\, M \equiv \pure\, M \qquad \interp[n+1]{}\, M \equiv \interp[n]{}\, M \bind \kw{step}^{+} \]
\end{definition}

The bind here is the flexibly graded bind of $\free^{\EE}$, which lets each leaf step from its own remaining grade. The run of a term after any number of steps is
then a graded tree, so \Cref{thm:tree-sound} bounds it.

\begin{corollary}[Bound on Graded Runs] \label{cor:grade-step}
  Let $\kw{step}$ be a grade-preserving step function for $P$. Let $M : P\, e$ with $\gr{e}{\kappa_1}{\kappa_2}$. For all $n$ and every trace $(w,\, \langle e', L \rangle) \in \kw{Tr}\, \erase{\interp[n]{}\, M}$,
  \begin{itemize}
    \item the word $w$ composes from $\kappa_1$ with $\kw{gr}\, w \cdot e' \le_{\kappa_1,\kappa_2} e$;
    \item if $L$ is a value, then $\kw{gr}\, w \le_{\kappa_1,\kappa_2} e$.
  \end{itemize}
\end{corollary}
\begin{proof}
  \Cref{thm:tree-sound} for the tree $\interp[n]{}\, M$. For a value $L : P\, e'$, the condition of \Cref{def:grade-step} gives the premise of its second item.
\end{proof}

\Cref{cor:grade-step} bounds whatever $\kw{step}$ does. A step function which never steps satisfies \Cref{def:grade-step}. So does one which steps every term to itself. For either, the corollary says nothing about how a term runs.
Grade soundness must bound a semantics given without grades. Existing proofs of
grade soundness have this form. They bound an ungraded monad by a predicate
lifting indexed by grades \cite{katsumataParametricEffectMonads2014a}. We therefore relate $\kw{step}$ to
a step function $\kw{step}_Q : Q \rightarrow \kw{Maybe}\, (\free\, Q)$ on a type
$Q$ of ungraded closed terms, some of which are values. We write
$\interp[n]_Q$ for its run of $n$ steps, defined as in \Cref{def:run} with the
bind of $\free$.

\begin{definition}[Erasure of a Step Function] \label{def:step-erase}
  An \emph{erasure} of a grade-preserving step function $\kw{step}$ for $P$ to
  $\kw{step}_Q$ is a function $\erase{\aop} : \fa{\{e\}} P\, e \rightarrow Q$
  such that, for every $M : P\, e$,
  \begin{itemize}
    \item $\erase{\aop} \fmap \kw{step}\, M = \kw{step}_Q\, \erase{M}$, where
      $\erase{\aop}$ erases a tree by \Cref{def:erase-tree};
    \item $M$ is a value whenever $\erase{M}$ is.
  \end{itemize}
\end{definition}

The first condition makes the two step functions agree step for step. The second makes a term a value whenever its erasure is one. Since erasure commutes with bind (\Cref{lem:erase-bind}), the two runs
then agree after any number of steps.
\begin{lemma}[Erasure of Runs] \label{lem:erase-run}
  If $\erase{\aop}$ is an erasure of $\kw{step}$ to $\kw{step}_Q$, then
  $\erase{\interp[n]{}\, M} = \interp[n]_Q\, \erase{M}$ for all $n$ and $M : P\, e$.
\end{lemma}
\begin{proof}
  By induction on $n$ using the first condition at each leaf and \Cref{lem:erase-bind}.
\end{proof}

\begin{theorem}[Grade Soundness] \label{thm:grade-sound}
  Let $\erase{\aop}$ be an erasure of $\kw{step}$ to $\kw{step}_Q$. Let $M : P\, e$ with $\gr{e}{\kappa_1}{\kappa_2}$. For all $n$ and every trace $(w,\, L) \in \kw{Tr}\, (\interp[n]_Q\, \erase{M})$,
  \begin{itemize}
    \item the word $w$ composes from $\kappa_1$;
    \item a path of $\interp[n]{}\, M$ with the word $w$ ends at a leaf $L' : P\, e'$ with
      $\erase{L'} = L$ and $\kw{gr}\, w \cdot e' \le_{\kappa_1,\kappa_2} e$;
    \item if $L$ is a value, then $\kw{gr}\, w \le_{\kappa_1,\kappa_2} e$.
  \end{itemize}
\end{theorem}
\begin{proof}
  By \Cref{lem:erase-run}, $\interp[n]_Q\, \erase{M} = \erase{\interp[n]{}\, M}$.
  \Cref{gpcf:trace-bound} applies to $\interp[n]{}\, M$ with $f$ the erasure of terms. For the third item, $L'$ is a value by the second condition, so
  $\kw{gr}\, w \le e$ as in \Cref{cor:grade-step}.
\end{proof}

Graded monadic PCF provides an erasure to monadic PCF
(\Cref{sec:sound-erasure}), so its grade soundness is \Cref{thm:grade-sound}.
Effectful PCF provides an erasure to an ungraded call-by-value PCF
(\Cref{sec:ext-eff}). Since its effects serve as grades, its effect soundness
is \Cref{thm:grade-sound} as well.


\section{Graded Monadic PCF}
\label{sec:gpcf}

Our first instance is graded monadic PCF, \gpcf{}, a call-by-name PCF
\cite{plotkinLCFConsideredProgramming1977} whose monad type is indexed by grades. It has general recursion inside the monad. Its terms of monadic type carry
grades. Its step function is grade-preserving on them (\Cref{def:grade-step}). Erasing its grades gives monadic PCF, \mpcf{}, in which
the same terms run without grades. The two type theories step in lockstep, so the grade of a
term bounds the traces of its erasure (\Cref{thm:grade-sound,sec:sound-erasure}).

\subsection{Syntax}
\label{sec:gpcf-syntax}

\begin{figure}[t]
\[
\begin{array}[t]{@{}l@{}}
  \Sf{data}\, \Sf{Ty} : \SET\, \Sf{where} \\[-2pt]
  \begin{array}{@{\hspace{5pt}}l@{\, \mathbin{:}\, }l@{}}
    \Sf{nat} & \Sf{Ty} \\
    \Rightarrow & \Sf{Ty} \rightarrow \Sf{Ty} \rightarrow \Sf{Ty} \\
    \mon{} & (\kappa_1 \gto \kappa_2) \rightarrow \Sf{Ty} \rightarrow \Sf{Ty}
  \end{array} \\ \noalign{\vskip 8pt}
  \Sf{data}\ {\ni}\, : \Sf{List}\, \Sf{Ty} \rightarrow \Sf{Ty} \rightarrow \SET\, \Sf{where}\\[-2pt]
  \begin{array}{@{\hspace{5pt}}l@{\, \mathbin{:}\, }l@{}}
    \Sf{here} & \Gamma \triangleright \tau \ni \tau \\
    \Sf{there} & \Gamma \ni \tau \rightarrow \Gamma \triangleright \sigma \ni \tau
  \end{array}
\end{array}
\qquad\qquad
\begin{array}[t]{@{}l@{}}
  \kw{data}\ {\vdash}\, : \kw{List}\, \kw{Ty} \rightarrow \kw{Ty} \rightarrow \SET\, \kw{where}\\[-2pt]
  \begin{array}{@{\hspace{5pt}}l@{\, \mathbin{:}\, }l@{}}
    \kw{var} & \Gamma \ni \tau \rightarrow \Gamma \vdash \tau \\
    \kw{lit} & \NN \rightarrow \Gamma \vdash \kw{nat} \\
    \kw{succ} & \Gamma \vdash \kw{nat} \rightarrow \Gamma \vdash \kw{nat} \\
    \kw{pred} & \Gamma \vdash \kw{nat} \rightarrow \Gamma \vdash \kw{nat} \\
    \kw{ifz} & \Gamma \vdash \kw{nat} \rightarrow \Gamma \vdash \tau \rightarrow \Gamma \vdash \tau \rightarrow \Gamma \vdash \tau \\
    \kw{lam} & \Gamma \triangleright \tau \vdash \sigma \rightarrow \Gamma \vdash (\tau \Rightarrow \sigma) \\
    \kw{app} & \Gamma \vdash (\tau \Rightarrow \sigma) \rightarrow \Gamma \vdash \tau \rightarrow \Gamma \vdash \sigma \\
    \kw{op} & (o : \kw{O}) \rightarrow \Gamma \vdash \kw{nat} \rightarrow \Gamma \vdash \mon[\kw{in}\, o \gto \kw{out}\, o]{\kw{gr}\, o}\, \kw{nat} \\
    \kw{ret} & \Gamma \vdash \tau \rightarrow \Gamma \vdash \mon[\kappa \gto \kappa]{1}\, \tau \\
    \kw{bnd} & \Gamma \vdash \mon{e_1}\, \tau \rightarrow \Gamma \triangleright \tau \vdash \mon{e_2}\, \sigma \rightarrow \Gamma \vdash \mon{e_1 \cdot e_2}\, \sigma \\
    \kw{fix} & \Gamma \triangleright \mon{e}\, \tau \vdash \mon{e}\, \tau \rightarrow \Gamma \vdash \mon{e}\, \tau \\
    \kw{coe} & e_1 \leq e_2 \rightarrow \Gamma \vdash \mon{e_1}\, \tau \rightarrow \Gamma \vdash \mon{e_2}\, \tau
  \end{array}
\end{array}
\]
\caption{Intrinsically typed syntax of graded monadic PCF, \gpcf{}. In $\kw{bnd}$, the grade $e_1$ has type $\kappa_1 \gto \kappa_2$ and $e_2$ has type $\kappa_2 \gto \kappa_3$.}
\label{fig:gpcf}
\label{fig:gpcf-full}
\end{figure}

We define \gpcf{} in \Cref{fig:gpcf} using intrinsically typed syntax \cite{altenkirchMonadicPresentationsLambda1999,bentonStronglyTypedTerm2012,allaisTypeandscopeSafePrograms2017,kokkeProgrammingLanguageFoundations2020}. The type $\Gamma \vdash \tau$ captures the terms typable in the context $\Gamma$ at type $\tau$, so we think of the constructors as typing rules. Our variables are typed de~Bruijn indices, $\Gamma \ni \tau$. We write $\triangleright$ for context extension and $M[N]$ for the substitution of $N : (\Gamma \vdash \tau)$ into $M : (\Gamma \triangleright \tau \vdash \sigma)$, which preserves typing by construction \cite{bentonStronglyTypedTerm2012,allaisTypeandscopeSafePrograms2017}.

Outside of the monad, \gpcf{} is standard PCF without fixpoints. It has natural numbers ($\kw{lit}$, $\kw{succ}$, $\kw{pred}$, and the conditional $\kw{ifz}$) and functions ($\kw{lam}$, $\kw{app}$). Computational effects happen only in the monad type, $\mon[\kappa_1 \gto \kappa_2]{e}\, \tau$, which is indexed by a grade $e : \kappa_1 \gto \kappa_2$ from a typed pomonoid $\EE$ (\Cref{def:pomonoid}). When the types of a grade are clear, we leave them implicit and write $\mon{e}\, \tau$. We assume a collection of operations, $o \in \kw{O}$, such as the file operations of \Cref{sec:overview}, each with a grade $\kw{gr}\, o : \kw{in}\, o \gto \kw{out}\, o$ as before. The term $\kw{op}\, o\, M$ passes the natural number $M$ to the operation and returns its result. Its grade is $\kw{gr}\, o$. The terms $\kw{ret}$ and $\kw{bnd}$ are the return and bind of a graded monad. The term $\kw{ret}$ has the grade $1$. The term $\kw{bnd}$ sequences the grades of its parts as $e_1 \cdot e_2$, whose types run from the input $\kappa_1$ through $\kappa_2$ to the output $\kappa_3$. Fixpoints are only available at monadic type so that a term which may not terminate says so in its type. Finally, $\kw{coe}$ weakens a grade. It is a minimal form of subtyping. Since only grades of the same type can be compared, a coercion cannot change the input or output type of a grade. In examples, we use named variables in place of de~Bruijn indices. We write $\bnd{x}{M} N$ for $\kw{bnd}\, M\, N$, $\sq{M} N$ when $N$ ignores the result of $M$, $\op{o}\, M$ for $\kw{op}\, o\, M$, and $\ret\, 0$ for $\ret\, (\kw{lit}\, 0)$. We omit the argument of an operation when it plays no part.

Branching and recursion use the structure of the grades only through coercion, which is where the operations of Kleene algebra enter. A conditional at monadic type requires both branches at a single grade, such as the sum $e_1 + e_2$ of their grades. The countably many results of an operation thus reach the grade only through the finitely many branches of the conditionals which inspect them. A fixpoint requires its body at the grade assumed for the recursive call. Kleene star provides such grades for loops.

\subsection{Semantics}
\label{sec:gpcf-semantics}

We give \gpcf{} a monadic small-step semantics \cite{dagninoMonadicTypeAndEffectSoundness2025}, adapted to intrinsically typed syntax. Since the type of a term is part of its syntax, the form of a step can depend on it. A term of non-monadic type, $\kw{nat}$ or $\tau \Rightarrow \sigma$, performs no operations, so it steps to a term. A term of monadic type steps to a tree of the flexibly graded freer monad (\Cref{gpcf:freer}). Its leaves are the residual terms with their remaining grades. Since $\free^{\EE}$ takes $\EE$-graded types (\Cref{def:gradedtype}), we make the closed terms of each monadic type an $\EE$-graded type whose coercion is $\kw{coe}$. For a type $\tau$, we have:
  \[ \kw{Graded}\, \tau\, \{\kappa\, \kappa'\}\, e' \equiv \bullet \vdash \mon[\kappa \gto \kappa']{e'}\, \tau \]

\begin{definition}[Interpretation of Types] \label{gpcf:interpty} \label{mpcf:interpty}
  The \emph{interpretation} of a type is the codomain of the step function at that type:
  \begin{mathpar}
    \interp{}\, \Sf{nat} \equiv \bullet \vdash \Sf{nat}

    \interp{}\, (\tau \Rightarrow \sigma) \equiv \bullet \vdash (\tau \Rightarrow \sigma)

    \interp{}\, (\mon[\kappa_1 \gto \kappa_2]{e}\, \tau) \equiv \free[e]^{\EE}\, (\kw{Graded}\, \tau)
  \end{mathpar}
\end{definition}

Our step function then has the type $\kw{step} : (\bullet \vdash \tau) \rightarrow \kw{Maybe}\, (\interp{}\, \tau)$. It either reduces a closed term to an element of its interpretation or returns $\kw{nothing}$ when the term does not reduce (\Cref{fig:gpcf-step}). It uses a few helper functions. One of them, $\pure^{\interp{}}$, places a closed term in its own interpretation. It is a leaf at monadic type and the term itself otherwise. We divide $\kw{step}$ into four groups: the values, which do not step; the reduction of each redex; the coercions; and the congruence rules, which search for a redex. The case for $\kw{bnd}\, (\kw{coe}\, p\, M)\, N$ is matched before the congruence for $\kw{bnd}$. It recurses on $\kw{bnd}\, M\, N$, which is smaller but not a subterm, so $\kw{step}$ is defined by recursion on the size of terms.

\begin{figure}[t]
\begin{subfigure}[t]{0.56\textwidth}
\(\begin{array}[t]{@{}l@{}}
  \kw{step} : (\bullet \vdash \tau) \rightarrow \kw{Maybe}\, (\interp{}\, \tau) \\[-2pt]
  \begin{array}{@{}l@{\, \mathbin{\equiv}\, }l@{}}
    \kw{step}\, (\kw{lit}\, n)  & \kw{nothing} \\
    \kw{step}\, (\kw{lam}\, M)  & \kw{nothing} \\
    \kw{step}\, (\kw{ret}\, M)  & \kw{nothing}
  \end{array} \\ \noalign{\vskip 8pt}
  \begin{array}{@{}l@{\, \mathbin{\equiv}\, }l@{}}
    \kw{step}\, (\kw{succ}\, (\kw{lit}\, n)) & \kw{spure}\, (\kw{lit}\, (n+1)) \\
    \kw{step}\, (\kw{pred}\, (\kw{lit}\, n)) & \kw{spure}\, (\kw{lit}\, (n-1)) \\
    \kw{step}\, (\kw{ifz}\, (\kw{lit}\, 0)\, M\, N) & \kw{spure}\, M \\
    \kw{step}\, (\kw{ifz}\, (\kw{lit}\, (n{+}1))\, M\, N) & \kw{spure}\, N \\
    \kw{step}\, (\kw{app}\, (\kw{lam}\, M)\, N) & \kw{spure}\, M[N] \\
    \kw{step}\, (\kw{op}\, o\, (\kw{lit}\, n)) & \kw{just}\, (\kw{node}\, o\, n \\
    \multicolumn{1}{@{}l@{\phantom{\, \mathbin{\equiv}\, }}}{} & \quad (\pure \circ \kw{ret} \circ \kw{lit})) \\
    \kw{step}\, (\kw{bnd}\, (\kw{ret}\, M)\, N) & \kw{spure}\, N[M] \\
    \kw{step}\, (\kw{fix}\, M) & \kw{spure}\, M[\kw{fix}\, M]
  \end{array} \\ \noalign{\vskip 8pt}
  \begin{array}{@{}l@{\, \mathbin{\equiv}\, }l@{}}
    \kw{step}\, (\kw{coe}\, p\, M) & \kw{coerce}_p \fmap \kw{step}\, M \\
    \kw{step}\, (\kw{bnd}\, (\kw{coe}\, p\, M)\, N) & \kw{coerce}_{\kw{monoR}\, p} \\
    \multicolumn{1}{@{}l@{\phantom{\, \mathbin{\equiv}\, }}}{} & \quad {} \fmap \kw{step}\, (\kw{bnd}\, M\, N)
  \end{array} \\ \noalign{\vskip 8pt}
  \begin{array}{@{}l@{\, \mathbin{\equiv}\, }l@{}}
    \kw{step}\, (\kw{succ}\, M) & \kw{cong}\, \kw{succ}\, (\kw{step}\, M)  \\
    \kw{step}\, (\kw{pred}\, M) & \kw{cong}\, \kw{pred}\, (\kw{step}\, M)  \\
    \kw{step}\, (\kw{ifz}\, M\, N\, P) & \kw{cong}\, (\lam{M'} \kw{ifz}\, M'\, N\, P)\, (\kw{step}\, M) \\
    \kw{step}\, (\kw{app}\, M\, N) & \kw{cong}\, (\lam{M'} \kw{app}\, M'\, N)\, (\kw{step}\, M) \\
    \kw{step}\, (\kw{op}\, o\, M)  & \kw{cong}\, (\kw{op}\, o)\, (\kw{step}\, M) \\
    \kw{step}\, (\kw{bnd}\, M\, N) & (\lam{t} t \bind \lam{M'} \pure\, (\kw{bnd}\, M'\, N)) \\
    \multicolumn{1}{@{}l@{\phantom{\, \mathbin{\equiv}\, }}}{} & \quad {} \fmap \kw{step}\, M
  \end{array}
\end{array}\)
\caption{\kw{step} function: values, reduction, coercion, and congruence}
\end{subfigure}
\hfill
\begin{subfigure}[t]{0.43\textwidth}
\(\begin{array}[t]{@{}l@{}}
  \pure^{\interp{}} : \fa{\{\tau\}} (\bullet \vdash \tau) \rightarrow \interp{}\, \tau \\[-2pt]
  \begin{array}{@{}l@{\, \mathbin{\equiv}\, }l@{}}
    \pure^{\interp{}}\, \{\kw{nat}\}\, M & M \\
    \pure^{\interp{}}\, \{\tau \Rightarrow \sigma\}\, M & M \\
    \pure^{\interp{}}\, \{\mon{e}\, \tau\}\, M & \pure\, M
  \end{array} \\ \noalign{\vskip 8pt}
  \kw{spure} : \fa{\{\tau\}} (\bullet \vdash \tau) \rightarrow \kw{Maybe}\, (\interp{}\, \tau) \\[-2pt]
  \kw{spure} \equiv \kw{just} \circ \pure^{\interp{}} \\ \noalign{\vskip 8pt}
  \kw{cong} : ((\bullet \vdash \sigma) \rightarrow (\bullet \vdash \tau)) \\[-2pt]
  \qquad \rightarrow \kw{Maybe}\, (\bullet \vdash \sigma) \rightarrow \kw{Maybe}\, (\interp{}\, \tau) \\[-2pt]
  \kw{cong}\, k \equiv (\pure^{\interp{}} \circ k) \fmap {} \\ \noalign{\vskip 8pt}
  \kw{step}^{+} : \fa{\{\tau\}} (\bullet \vdash \tau) \rightarrow \interp{}\, \tau \\[-2pt]
  \begin{array}{@{}l@{\, \mathbin{\equiv}\, }l@{\quad}l@{}}
    \kw{step}^{+}\, M & t & \text{if } \kw{step}\, M = \kw{just}\, t \\
    \kw{step}^{+}\, M & \pure^{\interp{}}\, M & \text{if } \kw{step}\, M = \kw{nothing}
  \end{array}
\end{array}\)
\caption{Helper functions for \kw{step}}
\end{subfigure}
\caption{Monadic small-step operational semantics of \gpcf{}.}
\label{fig:gpcf-step}
\label{mpcf:step}
\end{figure}

Reductions return their result using $\kw{spure}$, which places it in its interpretation and marks that the term has stepped. The exception is an operation, $\kw{op}\, o\, (\kw{lit}\, n)$, which steps to a single node for $o$. The leaf of this node for each result $x$ is $\kw{ret}\, (\kw{lit}\, x)$. Its grade $\kw{gr}\, o$ thus moves from the term onto the node, while the leaves, which perform nothing more, have the grade $1$. If a term is not a redex, we move recursively through the head of the term until we find one, then rebuild the term around its step. For a subterm of non-monadic type, $\kw{cong}$ rebuilds the term by mapping over the step of the subterm. If the subterm does not step, neither does the term. A coercion takes no step of its own. The step of $\kw{coe}\, p\, M$ maps $\kw{coerce}_p$ over the step of $M$. The step of $\kw{bnd}\, (\kw{coe}\, p\, M)\, N$ coerces the step of $\kw{bnd}\, M\, N$ by $\kw{monoR}\, p$ (\Cref{def:pomonoid}). A term and its erasure thus step in lockstep (\Cref{sec:sound-erasure}).

The congruence for $\kw{bnd}$, the only congruence whose subterm has monadic type, is where $\kw{step}$ relies on flexible grading. When $M$ steps to a tree, we rebuild $\kw{bnd}\, M'\, N$ at each leaf $M'$. If $M'$ has remaining grade $e'$, the rebuilt term has grade $e' \cdot e_2$, which differs from leaf to leaf. The continuation of the bind must therefore accept a leaf of any remaining grade and return a tree whose grade depends on it. The flexibly graded bind of $\free^{\EE}$ (\Cref{def:flexmonad}) accepts exactly such a continuation. A rigidly graded bind could not.

At monadic type, $\kw{step}$ is a grade-preserving step function for $\kw{Graded}\, \tau$ for all $\tau$ (\Cref{def:grade-step}). A term of monadic type runs for $n$ steps as in \Cref{def:run}. A term of non-monadic type runs in the same way by iterating $\kw{step}^{+}$, where we read $M \bind k$ as $k\, M$.

Our trees relate to a conventional small-step semantics in which a term steps to another term. Read as a relation, $\kw{step}$ takes a term to each leaf of its tree. The label of each such step is the word of the path to that leaf, which is empty or a single operation. The branching of the tree becomes non-determinism of the relation. For example, $\kw{op}\, o\, (\kw{lit}\, n)$ steps to $\kw{ret}\, (\kw{lit}\, m)$
for every result $m$. The traces of $\interp[n]{}\, M$ then correspond to the
reduction sequences of $M$ in this relation which take $n$ steps or end earlier in a value. The word of each trace spells their labels.

\subsection{Type and Grade Soundness}
\label{sec:gpcf-sound}
\label{sec:mpcf-sound}
\label{sec:sound-main}

For syntactic type soundness \cite{wrightSyntacticApproachType1994}, we want to prove two lemmas: progress and preservation. With intrinsically typed syntax, preservation is read off the type of $\kw{step}$, which takes a term to its own interpretation \cite{kokkeProgrammingLanguageFoundations2020,bachpoulsenIntrinsicallytypedDefinitionalInterpreters2018}. Progress requires inspecting $\kw{step}$. Progress is also why $\kw{step}$ may return $\kw{nothing}$. If values stepped to themselves, we could not tell a finished term, such as $\kw{ret}\, 0$, from one which never finishes, such as $\kw{fix}\, x.\, x$. The \emph{values} are $\kw{lit}\, n$, $\kw{lam}\, N$, and $\kw{ret}\, N$ under any number of coercions. Since \gpcf{} is call-by-name, $\kw{ret}\, N$ is a value whether or not $N$ is.

\begin{lemma}[Progress] \label{lem:gpcf-progress} \label{mpcf:progress}
  For $M : (\bullet \vdash \tau)$, $\kw{step}\, M = \kw{nothing}$ if and only if $M$ is a value.
\end{lemma}
\begin{proof}
  Values do not step by definition. The step of $\kw{coe}\, p\, M$ is $\kw{nothing}$ exactly when the step of $M$ is. Conversely, by induction on the size of $M$, every redex steps. A closed bind always steps by reduction, by its case for coercion, or by congruence. In each other case of congruence, if the subterm does not step then, by induction, it is a value. The term is then a redex. Because our syntax is intrinsically typed, there are no other cases. A term such as $\kw{succ}\, (\kw{lam}\, M)$, which would be stuck, cannot be written.
\end{proof}

The terms reached after $n$ steps are the leaves at the ends of the traces of $\interp[n]{}\, M$ (\Cref{def:traces}). We extend traces to the interpretations of the other types by saying that, for types $\kw{nat}$ and $\tau \Rightarrow \sigma$, a term $M$ has the single trace $(\varepsilon,\, M)$.

\begin{theorem}[Type Soundness] \label{thm:gpcf-typesound} \label{mpcf:typesound}
  Let $M : (\bullet \vdash \tau)$ and $n \in \NN$.
  \begin{itemize}
    \item If $\tau = \mon[\kappa_1 \gto \kappa_2]{e}\, \sigma$, then every trace $(w,\, \langle e', L \rangle) \in \kw{Tr}\, \erase{\interp[n]{}\, M}$ has $L : (\bullet \vdash \mon[\kappa' \gto \kappa_2]{e'}\, \sigma)$ for some $\kappa'$.
    \item Otherwise, the single trace $(\varepsilon,\, L)$ of $\interp[n]{}\, M$ has $L : (\bullet \vdash \tau)$.
  \end{itemize}
  In both cases, either $L$ is a value or $\kw{step}\, L \neq \kw{nothing}$.
\end{theorem}
\begin{proof}
  The type of $L$ is given by the types of $\interp[n]{}$, erasure, and $\kw{Tr}$, which is preservation. The rest is \Cref{lem:gpcf-progress}.
\end{proof}

A well-typed term therefore never gets stuck. Type soundness only inspects where a trace ends, while the trace bound constrains the operations along it. At monadic type, every value is $\kw{ret}\, N$ under some coercions. Since $\kw{ret}\, N$ has the grade $1$ and a coercion only increases a grade, every value meets the condition of \Cref{def:grade-step}. The graded runs of \gpcf{} are therefore bounded by \Cref{cor:grade-step}. For grade soundness, we relate them to the runs of ungraded terms (\Cref{sec:sound-erasure}).

The bound holds for every finite $n$, so it says nothing about termination. A term which never terminates, such as $\kw{fix}\, x.\, x$, has every grade. For Kleene algebra grades, $e \cdot 0 = 0$, so any term which ends in such a loop also has every grade, whatever it performs first. The bound $\kw{gr}\, w \cdot e' \le e$ then says nothing about its unfinished traces beyond the types of the grades. The types alone can still say a great deal, as they constrain every trace, finished or not.

\section{Soundness for Ungraded Terms}
\label{sec:sound-erasure}
\label{sec:mpcf}

We now give \gpcf{} an erasure (\Cref{def:step-erase}). Its grades take no part in the step function, so removing them should not change how a term runs. Removing the grades from \gpcf{} gives monadic PCF (\mpcf{}), an ungraded call-by-name PCF with a monad type $\mon{}\, \tau$ and no coercions. Its step function is that of \gpcf{} without the two cases for coercion and with the freer monad $\free$ in place of $\free^{\EE}$ (\Cref{app:mpcf}). The erasure of types and terms is direct.

\begin{definition}[Erasure]
  For any type of \gpcf{}, we have a type of \mpcf{} computed by erasing grade indices:
    \[ \erase{\kw{nat}} \equiv \kw{nat} \qquad \erase{\tau \Rightarrow \sigma} \equiv \erase{\tau} \Rightarrow \erase{\sigma} \qquad \erase{\mon[\kappa_1 \gto \kappa_2]{e}\, \tau} \equiv \mon{}\, \erase{\tau} \]
  For any term of \gpcf{}, we have a term of \mpcf{}, $\erase{\aop} : \Gamma \vdash_{\Sf{G}} \tau \rightarrow \erase{\Gamma} \vdash_{\Sf{M}} \erase{\tau}$, which maps each constructor to its counterpart in \mpcf{}, except for coercion, which it removes: $\erase{\kw{coe}\, p\, M} \equiv \erase{M}$. We lift these erasures to type interpretations, $\erase{\aop} : \CI_{\Sf{G}}\, \tau \rightarrow \CI_{\Sf{M}}\, \erase{\tau}$. At $\kw{nat}$ and $\tau \Rightarrow \sigma$, the lifted erasure is the erasure of terms. At monadic type, it erases the tree (\Cref{def:erase-tree}) and each leaf as a term.
\end{definition}

Erasure of trees respects their monadic structure (\Cref{lem:erase-bind}). Erasure of terms commutes with substitution, $\erase{M[N]} = \erase{M}[\erase{N}]$, as it acts constructor by constructor. With these two facts, the step functions of \gpcf{} and \mpcf{} agree step by step.

\begin{lemma}[Erasure of Interpretation] \label{lem:erasureinterp}
  For $M : (\bullet \vdash_{\Sf{G}} \tau)$, we have $\erase{\aop} \fmap \kw{step}_{\Sf{G}}\, M = \kw{step}_{\Sf{M}}\, \erase{M}$. Moreover, $M$ is a value whenever $\erase{M}$ is.
\end{lemma}
\begin{proof}
  The first part is by induction on the size of $M$. On the cases shared with \mpcf{}, the two definitions agree because erasure commutes with substitution and with bind (\Cref{lem:erase-bind}). The step of $\kw{coe}\, p\, M$ is the step of $M$, coerced. Likewise, the step of $\kw{bnd}\, (\kw{coe}\, p\, M)\, N$ is the step of $\kw{bnd}\, M\, N$, coerced. Both erase as their uncoerced counterparts, since erasure removes coercions. A term which erases to a value is a value up to coercion, hence a value.
\end{proof}

Our soundness theorem for ungraded terms is a statement about the \mpcf{} terms which we run. It uses the grades of the \gpcf{} terms which we type. We connect the two by ascription.

\begin{definition}[Grade Ascription]
  For a term of \mpcf{}, $M : (\bullet \vdash_{\Sf{M}} \mon{}\, \tau)$, an \emph{ascription} at grade $\gr{e}{\kappa_1}{\kappa_2}$ is a term of \gpcf{}, $M' : (\bullet \vdash_{\Sf{G}} \mon[\kappa_1 \gto \kappa_2]{e}\, \tau')$, such that $\erase{\tau'} = \tau$ and $\erase{M'} = M$.

We write $M' \in M^e$ when $M'$ is an ascription of $M$ at $e$.
\end{definition}

An ascription is a grading of an ungraded term. A term may have many ascriptions, at many grades, or none at all. Running the term needs none of them.

\begin{theorem}[Grade Soundness of \gpcf{}] \label{gpcf:gradesound}
  Let $M : (\bullet \vdash_{\Sf{M}} \mon{}\, \tau)$ and $M' \in M^e$ with $\gr{e}{\kappa_1}{\kappa_2}$. For all $n$ and $(w,\, L) \in \kw{Tr}\, (\interp[n]_{\Sf{M}}\, M)$,
  \begin{itemize}
    \item the word $w$ composes from $\kappa_1$;
    \item there are $\kappa'$ and a path of $\interp[n]_{\Sf{G}}\, M'$ with the word $w$ which ends at a leaf $L' : (\bullet \vdash_{\Sf{G}} \mon[\kappa' \gto \kappa_2]{e'}\, \tau')$ with $\erase{L'} = L$, such that $\kw{gr}\, w \cdot e' \le_{\kappa_1,\kappa_2} e$;
    \item if $L$ is a value, then $\kappa' = \kappa_2$ and $\kw{gr}\, w \le_{\kappa_1,\kappa_2} e$.
  \end{itemize}
\end{theorem}
\begin{proof}
  By \Cref{lem:erasureinterp}, erasure at monadic type is an erasure of $\kw{step}_{\Sf{G}}$ to $\kw{step}_{\Sf{M}}$ (\Cref{def:step-erase}). The theorem is \Cref{thm:grade-sound} for $M'$. For the third item, $L'$ is a value, $\kw{ret}\, N$ under some coercions, so its grade has the type $\kappa_2 \gto \kappa_2$.
\end{proof}

Finally, in any monad refined by a graded one, the run of an ungraded term underlies an element of the graded monad at the grade of its ascription (\Cref{app:transfer}).


\section{Examples}
\label{sec:examples}

Each example chooses a typed pomonoid of grades and gives each operation its
grade. Its guarantee for the ungraded terms of \mpcf{} then follows from \Cref{gpcf:gradesound}. In the first two examples, the guarantee concerns the run of their trees in a state monad by $\kw{init}$ (\Cref{sec:trees-free}). As $\kw{gr}$ gives each operation a single grade, an operation which
may run at several grades is given one copy for each. Erasure keeps the copies. Each copy runs as the operation it copies.

\subsection{Lock Discipline}
\label{sec:ex-locks}

A thread acquires and releases numbered locks. Its state is the set of locks it holds. We follow the discipline of lock levels against deadlock
\cite{suenagaTypeBasedDeadlockFreedomVerification2008}, which
\citet{gordonPolymorphicIterableSequential2021} recasts as an effect quantale.
A thread may acquire a lock only above every lock it holds, but it may release any lock it holds. Acquiring in this order rules out a cycle of threads waiting on each other. A thread also never waits on a lock it already holds.

The grade types are the finite sets $H$ of held locks. A grade $H \gto H'$ is a
set of words of operations, each of which the discipline runs from $H$ to $H'$.
Grades sequence by concatenation and are ordered by inclusion. With union and
star, they form a typed Kleene algebra. Each locking operation has a copy for every set at which the discipline allows it. The grade of each copy is its one-letter word:
\[
  \op{acq}_{\ell,H} : H \gto H \uplus \{\ell\} \quad \text{when $\ell$ lies above every lock in $H$}
  \qquad\qquad \op{rel}_{\ell,H} : H \uplus \{\ell\} \gto H
\]
where $\uplus$ is disjoint union. Every other operation keeps the held locks, so
it has a copy at $H \gto H$ for every $H$. We leave the sets implicit in terms.

As a running example, a bank moves money between two accounts, $a$ and $b$,
guarded by the locks $1$ and $2$. The operation $\op{debit}$ takes a unit from $a$, while $\op{credit}$ adds a unit to $b$. A transfer takes both locks in order:
\[
  \kw{transfer} \teq \bnd{x}{\op{acq}_1} \sq{\op{acq}_2} \sq{\op{debit}} \sq{\op{credit}} \sq{\op{rel}_1} \sq{\op{rel}_2} \ret\, x
  \ :\ \mon[\emptyset \gto \emptyset]{t}\, \kw{nat}
\]
where $t = \op{acq}_1 \cdot \op{acq}_2 \cdot \op{debit} \cdot \op{credit} \cdot \op{rel}_1 \cdot \op{rel}_2$.
The term $\kw{transfer}$ releases the lock $1$ first, as sets of held locks allow. A transfer from
$b$ to $a$ must also take the lock $1$ first. The term $\sq{\op{acq}_2} \op{acq}_1$
has no grade, since $\op{acq}_1$ has no copy at $\{2\}$. Two transfers which
each lock their source account first can deadlock. The typing rules out the transfer which locks $2$ first. A teller repeats transfers until it is told to stop:
\[
  \kw{teller} \teq \fix{r} \bnd{x}{\kw{transfer}} \ifzte{x}{\ret\, 0}{r}
  \ :\ \mon[\emptyset \gto \emptyset]{t^{+}}\, \kw{nat}
\]
where $e^{+} = e \cdot e^{\star}$.
The file protocol of \Cref{sec:overview-surface} is the same construction with the two states $\mathit{Closed}$ and $\mathit{Open}$.

We run terms in the monad
$\kw{L}\, A \equiv \mathcal{H} \times \NN \rightarrow \kw{Maybe}\, (A \times \mathcal{H} \times \NN)$,
where $\mathcal{H}$ is the set of finite sets of locks. Its state holds the set of held locks and the remaining work. An operation outside the discipline fails with $\kw{nothing}$. Acquiring a lock
returns the remaining work and decrements it, so the teller stops when
the work runs out, while $\op{debit}$ and $\op{credit}$ leave the state
unchanged. By induction on trees, the run of a tree in $\kw{L}$ fails
only if the word of one of its traces breaks the discipline.

\begin{corollary}[Lock Safety] \label{cor:lock-safe}
  Let $M : (\bullet \vdash_{\Sf{M}} \mon{}\, \tau)$ and $M' \in M^e$
  with $\gr{e}{H}{H'}$. For all $n$ and $k$,
  $\initm{\kw{L}}\, (\interp[n]_{\Sf{M}}\, M)\, (H,\, k) \neq \kw{nothing}$.
\end{corollary}
\begin{proof}
  By \Cref{gpcf:gradesound}, the word of every trace of
  $\interp[n]_{\Sf{M}}\, M$ composes from $H$, so the discipline runs it
  from $H$.
\end{proof}

The corollary holds after any number of steps, so it covers a run which never
stops. It rests on the bound for unfinished traces. A bound on finished traces
alone would say nothing about such a run. On a finished trace, the word also
ends at $H'$, so a term graded $\emptyset \gto \emptyset$ releases every lock it
acquires.

\subsection{Hoare Triples}
\label{sec:hoare}

Typed grades can also express Hoare triples \cite{kozenHoareLogicKleene1999}.
Graded Hoare logic \cite{gaboardiGradedHoareLogic2021} attaches a grade to each
triple of a program logic. Here, the triples are themselves the grades. Let
the grade types be predicates on a set $S$ of states. A grade $P \gto Q$ is a
relation $c$ on $S$ with the triple $\{P\}\, c\, \{Q\}$. That is, $c$ relates
every state satisfying $P$ only to states satisfying $Q$. Sequencing is relational composition, which gives the rule for sequences. The unit $1_P$ is the identity relation. The order is inclusion. With union and reflexive-transitive closure, the grades form a typed
Kleene algebra. Union is the rule for conditionals. The star of a grade $P \gto P$ is the rule for loops with the invariant $P$.

Each command $c$ acts on the state by a relation $\llbracket c \rrbracket$. We
take a copy $c_{P,Q}$ of $c$ for every triple
$\{P\}\, \llbracket c \rrbracket\, \{Q\}$. Each copy has the grade $\llbracket c \rrbracket : P \gto Q$. Kozen obtains the rule of consequence
from subtypes and typecasts \cite{kozenHoareLogicKleene1999}. We have no
subtyping between grade types. We instead add an operation
$\op{skip}_{P,Q}$ whenever $P$ implies $Q$. Its grade $P \gto Q$ is the identity relation. It does nothing when run.

We return to the bank of \Cref{sec:ex-locks}, now with the balances as the
state. The states are pairs $(a,\, b)$ of integers. We write $P_m$ for the predicate $a + b = m$. The command $\op{debit}$ takes a unit from $a$ and returns the
new balance of $a$, or $0$ once it is no longer positive. The command
$\op{credit}$ adds a unit to $b$. Each has a copy for every $m$:
\[
  \op{debit} : P_m \gto P_{m-1} \qquad \op{credit} : P_m \gto P_{m+1}
\]
The following term moves a positive balance of $a$ to $b$, one unit at a time:
\[
  \kw{mover} \teq \fix{r} \bnd{x}{\op{debit}} \sq{\op{credit}} \ifzte{x}{\ret\, 0}{r}
  \ :\ \mon[P_n \gto P_n]{(\op{debit} \cdot \op{credit})^{+}}\, \kw{nat}
\]
Each round returns the total to $n$, so the fixpoint needs only the unfolding of
$(\op{debit} \cdot \op{credit})^{+}$ at $P_n$. The loop invariant is part of the
typing.

We run terms in the state monad, $\kw{St}\, A \equiv S \rightarrow A \times S$.
Each command updates the state within its relation, while $\op{skip}$ does nothing. By induction on trees, a run from $s$ which ends in a leaf $L$ with the
state $s'$ follows a trace $(w,\, L)$ whose relation $\kw{gr}\, w$ relates $s$
to $s'$.

\begin{corollary}[Partial Correctness] \label{cor:hoare}
  Let $M : (\bullet \vdash_{\Sf{M}} \mon{}\, \tau)$ and $M' \in M^e$
  with $\gr{e}{P}{Q}$. Let $s$ satisfy $P$. For all $n$, if
  $\initm{\kw{St}}\, (\interp[n]_{\Sf{M}}\, M)\, s$ ends in a value with the
  state $s'$, then $s'$ satisfies $Q$.
\end{corollary}
\begin{proof}
  The run follows a trace $(w,\, L)$ with $(s,\, s') \in \kw{gr}\, w$, where $L$
  is a value. By \Cref{gpcf:gradesound}, $\kw{gr}\, w \le e$, so $(s,\, s') \in e$. As $e$ has the triple $\{P\}\, e\, \{Q\}$, the state $s'$ satisfies $Q$.
\end{proof}

Every run of $\kw{mover}$ which returns therefore keeps the total $n$ it
started with. A run which has not finished tells us more. By the first two items of \Cref{gpcf:gradesound}, its state satisfies the input type of its remaining
grade. That type is where the word of the trace ends. The term $\kw{mover}$
contains only the copies $\op{debit} : P_n \gto P_{n-1}$ and
$\op{credit} : P_{n-1} \gto P_n$. A run performs only the operations of its
term, so its word ends at $P_n$ or at $P_{n-1}$. The total is therefore $n$ or $n - 1$. An audit at any step finds at most one unit in flight. A Hoare triple for $\kw{mover}$ alone would not bound the total during a run, as it concerns only runs
which return. Our assertions are predicates on the state alone. Since the grade of an operation depends on neither its argument nor its result, an assertion cannot mention the values a term reads. The tests of Kleene algebra with tests can \cite{kozenHoareLogicKleene2000}. We cannot conclude that $a = 0$ when
$\kw{mover}$ returns, since that needs the value which the loop tests.

\subsection{Budgets}
\label{ex:gas}

Typed grades can track a resource. We assign each operation a cost. The cost of a word is the sum of the costs of its operations. Suppose we have budgets $n \in \NN$ as
grade types. Let a language $L$ be a grade $n \gto m$ when every word $w$ of $L$, run from the budget $n$, leaves at least $m$, that is, when $\Sf{cost}\, w + m \le n$. Grades sequence by concatenation, as costs add up. Ordered by inclusion and closed under union and under star at $n \gto n$, they form a typed Kleene algebra. An operation $o$ may run at
every pair of budgets with $\Sf{cost}\, o + m \le n$. We take a copy $o_{n,m}$
of $o$ for each such pair. Each copy has the cost of $o$ and the grade $\{o_{n,m}\} : n \gto m$. We leave the budgets implicit in terms. Let
$\op{compute}$ cost $1$, $\op{store}$ cost $5$, $\op{send}$ cost $10$, and
$\op{log}$ cost nothing. For every budget $f$,
\[
\begin{array}{@{}l@{\quad}l@{}}
  \kw{pay} \teq \sq{\op{compute}} \sq{\op{store}} \op{send}
    & : \mon[f+16 \gto f]{\op{compute}\cdot\op{store}\cdot\op{send}}\, \kw{nat} \\[2pt]
  \kw{notify} \teq \lam{x} \ifzte{x}{\op{send}}{\op{compute}}
    & : \kw{nat} \Rightarrow \mon[f+10 \gto f]{\op{send} + \op{compute}}\, \kw{nat} \\[2pt]
  \kw{logger} \teq \fix{r} \sq{\op{log}} r
    & : \mon[f \gto f]{\op{log}^{\star}}\, \kw{nat}
\end{array}
\]
The cheaper branch of $\kw{notify}$ runs $\op{compute}$ at the budgets $f + 10 \gto f$ and leaves the unused budget behind. Since a word composes from
the input type of the grade (\Cref{gpcf:gradesound}), no trace of a term whose
grade has type $n \gto m$, finished or not, costs more than $n$, while a
finished trace costs at most $n - m$. From a budget of $26$, the term
$\sq{\kw{pay}} \sq{\kw{notify}\, k} \kw{logger}$ therefore never spends more
than $26$ for any $k$, although it never stops. A loop at a fixed budget can
only repeat free operations such as $\op{log}$, as each round runs from the
budget $n$ back to $n$.


\section{Further Instances}
\label{sec:extensions}

We sketch two further instances, whose definitions are given in full in \Cref{app:poly,app:eff}. Each provides a grade-preserving step function for the terms which carry a grade (\Cref{def:grade-step}). Effectful PCF also erases to an ungraded type theory, so its effect soundness follows from \Cref{thm:grade-sound}. The extension with grade quantification has no such erasure, so its grades bound only its graded runs (\Cref{cor:grade-step}).

\subsection{Grade Quantification}
\label{sec:ext-poly}

We extend \gpcf{} to \pgpcf{} with universal and existential quantification over the grades of a given type $\kappa_1 \gto \kappa_2$. Grades are bound by higher-order abstract syntax in the metatheory. The terms which carry a grade are again those of monadic type, $\kw{Graded}$. Quantified types are not monadic, so a term of quantified type steps to a term. It steps by congruence or by one of two new reductions. The new reductions instantiate a generalization and unpack a package. The step function therefore remains grade-preserving on $\kw{Graded}$. A value at monadic type is still $\kw{ret}\, N$ under some coercions, so its grade lies above $1$. The graded runs of \pgpcf{} are therefore bounded by \Cref{cor:grade-step} (\Cref{thm:pgpcf-sound}). A term of \pgpcf{} need not erase to a term of \mpcf{}, since the body of a generalization is a metatheory function from grades to terms. It may choose a term by case analysis on its grade. Without an erasure, \Cref{thm:grade-sound} does not apply.

\subsection{Effectful PCF}
\label{sec:ext-eff}

Grades need not be attached to a monad. In a type-and-effect system, every term has an effect, while a function type records the effect of its body. We call the resulting call-by-value type theory \emph{effectful PCF}, \epcf{}. We write $\Gamma \vdash \tau \mathbin{!} e$ for its terms of type $\tau$ and effect $e$. We write $\tau \Rightarrow^{e} \sigma$ for the type of a function whose body has effect $e$. The effect of $\kw{app}\, M\, N$ is $e_1 \cdot e_2 \cdot e$, since we evaluate the function, then the argument, and then the body. For example, the loop of \Cref{sec:overview} becomes a function whose effect is recorded on its arrow. A function which wraps another adds to the effect on the arrow of its argument:
\begin{align*}
  \kw{drain} &\teq \fix{f\, x} \bnd{y}{\op{read}} \ifzte{y}{0}{(\sq{\op{print}\, y} f\, x)} \\
  &: \kw{nat} \Rightarrow^{r} \kw{nat} \\
  \kw{withFile} &\teq \lam{f} \lam{x} \sq{\op{open}} \bnd{y}{f\, x} \sq{\op{close}} y \\
  &: (\kw{nat} \Rightarrow^{e} \kw{nat}) \Rightarrow^{1} (\kw{nat} \Rightarrow^{\op{open} \cdot e \cdot \op{close}} \kw{nat})
\end{align*}
where $r = (\op{read}\cdot\op{print})^{\star}\cdot\op{read}$ and $e : \mathit{Open} \gto \mathit{Open}$. Both are values of effect $1$, as they perform nothing until applied. Application releases the effect on an arrow, so $\kw{withFile}\, \kw{drain}\, 0$ has the effect of $\kw{cat}$. Without quantification, $\kw{withFile}$ is written for a single effect $e$.

We take the effects of \epcf{} to be grades from a typed pomonoid $\EE$ so that a term of effect $e$ steps to a tree of grade $e$. Because every term carries an effect, the terms of every type $\tau$ form an $\EE$-graded type, $\bullet \vdash \tau \mathbin{!} \aop$. Every term steps to a tree:
  \[ \kw{step} : (\bullet \vdash \tau \mathbin{!} e) \rightarrow \kw{Maybe}\, (\free[e]^{\EE}\, (\bullet \vdash \tau \mathbin{!} \aop)) \]
Every congruence case now uses the flexibly graded bind. The subterm under evaluation runs first. Its remaining grade is followed by the effect of the rest of the term. A value is $\kw{lit}\, n$, $\kw{lam}\, M$, or $\kw{fix}\, M$ under some coercions, so its effect lies above $1$. With this condition on values, $\kw{step}$ is a grade-preserving step function.

Erasing the effects of \epcf{} gives an ungraded call-by-value PCF with operations, \vpcf{}. As in \gpcf{}, a coercion takes no step of its own. A coercion under an elimination moves onto the tree, so a term and its erasure step in lockstep (\Cref{lem:epcf-erase}). Effect soundness of \epcf{} (\Cref{thm:epcf-sound}) is therefore \Cref{thm:grade-sound}. The effect of a term bounds the computational effects of its erasure, the term that actually runs. The same theorem thus serves a call-by-name and a call-by-value type theory.


\section{Mechanization}
\label{sec:mechanization}

Our mechanization in Lean~4 \cite{demouraLean4Theorem2021}, using only its core
library, follows the division of the paper. The freer monad, its traces, and the
flexibly graded freer monad are defined once without reference to a particular
type theory. So is the proof of the trace bound. Each type theory then supplies
its intrinsically typed syntax and its step function, whose type is grade
preservation. The bound on its graded runs is a short corollary of the trace
bound. For graded monadic PCF and effectful PCF, an erasure lemma transfers the
bound to their ungraded type theories. As our type theories are intrinsically
typed, a term is its own typing derivation. Since $\kw{step}$ is an executable
function, a term can be run for $n$ steps. Its tree can then be explored along chosen results. Every numbered result of the paper, including those of the
appendices, is mechanized. The
terms of our examples are Lean terms whose grades Lean checks. A tactic for
inequations of grades discharges their coercions.

Lean~4 is intensional, so the equations between grade indices which extensional
type theory leaves implicit (\Cref{sec:bg-meta}) appear as explicit casts. Our
use of extensional type theory is conservative over intensional type theory with
function extensionality and uniqueness of identity proofs
\cite{hofmannConservativityEqualityReflection1996}. The development uses no
axioms beyond propositional extensionality and quotient soundness. It uses quotient soundness only to prove function extensionality.


\section{Related Work}
\label{sec:related}

\paragraph{Monadic operational semantics.}
\citet{dallagoEffectfulApplicativeBisimilarity2017} give a computational
$\lambda$-calculus a large-step monadic operational semantics. A term evaluates
to an element of the monad, the least upper bound of its $n$th approximations,
so the monad must be ordered. The tree of a term after $n$ steps plays the role
of such an approximation in our semantics. Since our theorems hold for every
$n$, we take no limit, so the freer monad needs no order.

\citet{dagninoMonadicTypeAndEffectSoundness2025} prove effect soundness for
type theories with a monadic operational semantics. They read effects as
predicate liftings over an ungraded monad. Our semantics adapts theirs, but we
prove grade soundness for type theories whose monad is graded. Our semantics is
type-directed, since only terms of monadic type step to trees. Intrinsic typing
reads the grade off each term, so subject reduction is the type of the step
function. Erasure then relates the graded semantics to an ungraded one
(\Cref{thm:grade-sound}).

Their predicate liftings form a rigidly graded monad. In such a monad, every
configuration produced by a step has the same remaining effect. Their lemma for
a single step (Lemma~34) gives each configuration its own split of its effect.
Their multi-step theorem (Theorem~35) exchanges the quantifiers. From the lemma,
it derives one split for all configurations of an effect. When each step
produces one configuration, the split of that configuration suffices. For
sequential effects in a branching monad, different configurations need
different remaining effects, as the leaves of $\kw{cat}$ do
(\Cref{sec:overview-trees}). The exchange then leaves a gap. Flexible grading gives each leaf its own remaining grade, so our trace bound
needs no single split.

\paragraph{Graded monads.}
Graded monads are indexed by an ordered monoid of grades
\cite{katsumataParametricEffectMonads2014a,fujiiFormalTheoryGraded2016a}. \citet{orchardUnifyingGradedParameterised2020a} introduce grading over a
category as well as the additional structure required to subsume parameterized
monads \cite{atkeyParameterisedNotionsComputation2009}. Our typed pomonoids are
such categories with ordered hom-sets (\Cref{sec:bg-grades}). For many examples,
it would be natural to introduce the additional structure as well.
\citet{sanadaCategoryGradedAlgebraicTheories2023} gives algebraic theories
graded by a category. Its effect system grades operations and handlers by the
morphisms. Its examples include protocols for sending and receiving typed data.
Its grading categories carry no order, which our typed pomonoids add. Flexibly
graded monads \cite{mcdermottFlexiblyGradedMonads2022} act on graded sets so that each value carries its own grade. McDermott and Uustalu call standard graded monads \emph{rigidly} graded. \citet{katsumataFlexiblePresentationsGraded2022a} use
flexible grading to present them. We use flexible grading for a different purpose. It gives each leaf of a partially evaluated tree its own remaining grade
(\Cref{sec:trees-graded}). In the semantics of graded monads, grade soundness
holds in a chosen model. \citet{katsumataParametricEffectMonads2014a} builds such models by
$\top\top$-lifting an ungraded monad along a fibration of predicates so that each grade bounds elements of the ungraded monad. We instead prove grade soundness operationally for every typed pomonoid of grades at once. Graded monads have been applied to sessions
\cite{orchardEffectsSessionsSessions2016a} and data-flow analyses \cite{ivaskovicDataFlowAnalysesEffects2020a}. Graded joinads model
control flow \cite{mycroftEffectSystemsRevisited2016a}. Granule
\cite{orchardQuantitativeProgramReasoning2019} implements graded monads
alongside graded comonads in a practical language.

\paragraph{Sequential effect systems.}
Effect systems in which the order of effects matters are called sequential.
\citet{gordonPolymorphicIterableSequential2021} gives them a common algebraic
structure, the effect quantale, within a polymorphic effect system. The same work surveys their categorical semantics. Where an effect quantale leaves a sequence
undefined, typed grades make it ill-typed (\Cref{sec:overview-surface}). Gordon
also shows that untyped Kleene algebras can serve as effect quantales.
\citet{tateSequentialSemanticsProducer2013} introduces effectors as an algebra of sequential effects and productors as their semantics. Effectors are more general than effect quantales \cite[Section~9.1]{gordonPolymorphicIterableSequential2021}. Graded monads are exactly the productors over a preordered monoid \cite[Proposition~6.2]{katsumataParametricEffectMonads2014a}.
\citet{mycroftEffectSystemsRevisited2016a} also consider Kleene algebras. They extend their control-flow algebras with a star for iteration and recursion.
\citet{marinoGenericTypeandeffectSystem2009} give a generic type-and-effect
system. Its soundness, mechanized in Twelf, holds for every discipline of
privileges satisfying their monotonicity requirements. The trace effects of
\citet{skalkaTypesTraceEffects2008} approximate the sequences of events a term may produce. Model checking then verifies these approximations against a policy. Resource usage
analysis \cite{igarashiResourceUsageAnalysis2005} bounds the sequence of
accesses to each resource by a prefix-closed set of traces. Like our language grades, trace effects denote sets of traces. Type-and-effect
systems for temporal properties
\cite{koskinenLocalTemporalReasoning2014,sekiyamaAlgebraicTemporalEffects2025}
also bound infinite traces. Each of
these systems has a syntactic proof of effect soundness for one type theory. Our
trace bound is proved once for every type theory whose terms step to graded
trees and every typed pomonoid of grades. Effect soundness of a type-and-effect
system then follows from it as for effectful PCF (\Cref{sec:ext-eff}).

\paragraph{Kleene algebra.}
Kleene algebra is complete for the regular languages \cite{kozenCompletenessTheoremKleene1994a}, whose
inclusion is decidable. Typed Kleene algebra \cite{kozenTypedKleeneAlgebra1998}
assigns each element an input and an output type. Its equations reduce to those of untyped Kleene algebra \cite{pousUntypingTypedAlgebras2012}. Kleene algebra with tests
subsumes propositional Hoare logic \cite{kozenHoareLogicKleene2000}. Kozen also reads a Hoare triple as a typing in typed Kleene algebra
\cite{kozenHoareLogicKleene1999}. Dijkstra monads \cite{maillardDijkstraMonadsAll2019} index a
monad by specifications, such as predicate transformers. Since every typed Kleene algebra is a typed pomonoid, typed Kleene algebras serve as our grades without change. Kleene monads
\cite{goncharovKleeneMonadsHandling2009a,goncharovShadesIterationElgot2023a,goncharovUnifyingCategoricalView2024} put iteration in the
monad. We put it in the grades.

\paragraph{Freer monads and intrinsically typed syntax.}
Our trees are the freer monad of \citet{kiselyovFreerMonadsMore2015} over operations which take and return natural numbers. These operations are the generic effects of \citet{plotkinComputationalEffectsOperations2004}. Interaction trees
\cite{xiaInteractionTreesRepresenting2020} are a coinductive variant of free
monads. They are interpreted into other monads by handlers
\cite{plotkinHandlersAlgebraicEffects2009}. Our trees are
inductive, since we observe a term after finitely many steps. Like a handler, the map $\kw{init}$ interprets them into other monads (\Cref{sec:trees-free}). Intrinsically typed syntax
\cite{altenkirchMonadicPresentationsLambda1999,bentonStronglyTypedTerm2012,allaisTypeandscopeSafePrograms2017}
admits only well-typed terms. \citet{kokkeProgrammingLanguageFoundations2020}
derive an evaluator from progress and preservation. It runs for a bounded amount of fuel. \citet{bachpoulsenIntrinsicallytypedDefinitionalInterpreters2018} write monadic definitional interpreters that are type-safe by construction and also run with fuel.
Our step function is a small-step counterpart, which extends the guarantee from
types to grades. As in syntactic type soundness \cite{wrightSyntacticApproachType1994}, type
soundness follows from progress and preservation, where preservation is the type
of $\kw{step}$. Grade soundness follows from preservation and erasure instead
(\Cref{thm:grade-sound}).


\section{Conclusion and Future Work}
\label{sec:conclusion}

We have developed an operational approach to proving grade soundness in type theories with a graded monad. A term of monadic type steps to a tree of the freer monad. Intrinsic typing makes grade preservation the type of the step function. Grading the trees flexibly lets each leaf carry its own remaining grade. The grade of a tree then bounds the word of every path through it followed by the grade of what remains at its end. This trace bound is a fact about trees, proved once for every typed
pomonoid of grades. A type theory obtains grade soundness from it through a
grade-preserving step function and an erasure which commutes with the step function. The bound then holds for the ungraded term which runs. Graded monadic PCF obtains grade soundness in this way, while a call-by-value type-and-effect system obtains effect soundness. The extension with grade quantification has no erasure, so its grades bound only its graded runs. Models of the grades give the bound its meaning. Read as languages, grades contain every finished trace. Typed grades constrain every trace, finished or not. Over relations, they express Hoare triples. For the freer monad, flexible
grading also avoids the gap in the multi-step argument of
\citet{dagninoMonadicTypeAndEffectSoundness2025}.

Two future directions are evident from our language perspective. We can consider
extensions to $\omega$-regular languages, which would let us reason about coinductive
trees for infinite runs. Such grades could express liveness properties, as the
algebraic temporal effects of \citet{sekiyamaAlgebraicTemporalEffects2025} do.
In the other direction, we can consider guarded Kleene algebra with tests \cite{smolkaGuardedKleeneAlgebra2020a}. Restricting union and star to guarded forms would let us reason about trees whose branching depends on tests.

From the perspective of graded monads, we do not use the full power
of flexible grading, whose signatures may give each argument of an operation its
own grade \cite{katsumataFlexiblePresentationsGraded2022a}. In our trees, every child of a node shares one
grade. It is unclear whether children of different grades are
meaningful in our semantic setting. Finally, we have used monadic operational semantics to handle computational effects, but we might hope for \emph{co}monadic
operational semantics to handle \emph{co}effects
\cite{gaboardiCombiningEffectsCoeffects2016}.


\section*{AI Use}

Generative AI was not used in the research process. Anthropic's Claude was used to translate the human-written soundness proofs from Agda and to integrate them into an existing human-written Lean~4 mechanization of the languages and semantics. It was also used to port the written examples with Lean~4 metaprogramming utilities and to clean up the mechanization.

\section*{Data-Availability Statement}

The results of the paper and its examples are checked in Lean~4, using only
its core library. The development is provided on the first author's website.

\bibliographystyle{ACM-Reference-Format}
\bibliography{ref}

@inproceedings{allaisTypeandscopeSafePrograms2017,
  title = {Type-and-Scope Safe Programs and Their Proofs},
  booktitle = {Proceedings of the 6th {{ACM SIGPLAN Conference}} on {{Certified Programs}} and {{Proofs}}},
  author = {Allais, Guillaume and Chapman, James and McBride, Conor and McKinna, James},
  year = 2017,
  month = jan,
  pages = {195--207},
  publisher = {ACM},
  address = {Paris France},
  doi = {10.1145/3018610.3018613},
  urldate = {2026-11-12},
  isbn = {978-1-4503-4705-1},
  langid = {english},
}

@incollection{altenkirchMonadicPresentationsLambda1999,
  title = {Monadic {{Presentations}} of {{Lambda Terms Using Generalized Inductive Types}}},
  booktitle = {Computer {{Science Logic}}},
  author = {Altenkirch, Thorsten and Reus, Bernhard},
  editor = {Flum, J{\"o}rg and {Rodriguez-Artalejo}, Mario},
  year = 1999,
  series = {Lecture {{Notes}} in {{Computer Science}}},
  volume = {1683},
  pages = {453--468},
  publisher = {Springer Berlin Heidelberg},
  address = {Berlin, Heidelberg},
  doi = {10.1007/3-540-48168-0_32},
  urldate = {2026-11-12},
  isbn = {978-3-540-66536-6 978-3-540-48168-3},
  langid = {english},
}

@article{atkeyParameterisedNotionsComputation2009,
  title = {Parameterised Notions of Computation},
  author = {Atkey, Robert},
  year = 2009,
  month = jul,
  journal = {Journal of Functional Programming},
  volume = {19},
  number = {3-4},
  pages = {335--376},
  issn = {0956-7968, 1469-7653},
  doi = {10.1017/S095679680900728X},
  urldate = {2026-03-24},
  copyright = {https://www.cambridge.org/core/terms},
  langid = {english},
}

@article{bachpoulsenIntrinsicallytypedDefinitionalInterpreters2018,
  title = {Intrinsically-Typed Definitional Interpreters for Imperative Languages},
  author = {Bach Poulsen, Casper and Rouvoet, Arjen and Tolmach, Andrew and Krebbers, Robbert and Visser, Eelco},
  year = 2018,
  month = jan,
  journal = {Proceedings of the ACM on Programming Languages},
  volume = {2},
  number = {POPL},
  pages = {1--34},
  issn = {2475-1421},
  doi = {10.1145/3158104},
  urldate = {2026-11-04},
  langid = {english},
}

@article{bentonStronglyTypedTerm2012,
  title = {Strongly {{Typed Term Representations}} in {{Coq}}},
  author = {Benton, Nick and Hur, Chung-Kil and Kennedy, Andrew J. and McBride, Conor},
  year = 2012,
  month = aug,
  journal = {Journal of Automated Reasoning},
  volume = {49},
  number = {2},
  pages = {141--159},
  issn = {0168-7433, 1573-0670},
  doi = {10.1007/s10817-011-9219-0},
  urldate = {2026-11-12},
  copyright = {http://www.springer.com/tdm},
  langid = {english},
}

@article{brzozowskiDerivativesRegularExpressions1964,
  title = {Derivatives of {{Regular Expressions}}},
  author = {Brzozowski, Janusz A.},
  year = 1964,
  month = oct,
  journal = {Journal of the ACM},
  volume = {11},
  number = {4},
  pages = {481--494},
  issn = {0004-5411, 1557-735X},
  doi = {10.1145/321239.321249},
  urldate = {2026-11-12},
  langid = {english},
}

@article{dagninoMonadicTypeAndEffectSoundness2025,
  title = {Monadic {{Type-And-Effect Soundness}}},
  author = {Dagnino, Francesco and Giannini, Paola and Zucca, Elena},
  editor = {Aldrich, Jonathan and Silva, Alexandra},
  year = 2025,
  journal = {LIPIcs, Volume 333, ECOOP 2025},
  volume = {333},
  pages = {7:1-7:31},
  publisher = {Schloss Dagstuhl -- Leibniz-Zentrum f\"ur Informatik},
  issn = {1868-8969},
  doi = {10.4230/LIPICS.ECOOP.2025.7},
  urldate = {2026-10-23},
  copyright = {Creative Commons Attribution 4.0 International license, info:eu-repo/semantics/openAccess},
  isbn = {9783959773737},
  langid = {english},
}

@inproceedings{dallagoEffectfulApplicativeBisimilarity2017,
  title = {Effectful Applicative Bisimilarity: {{Monads}}, Relators, and {{Howe}}'s Method},
  shorttitle = {Effectful Applicative Bisimilarity},
  booktitle = {2017 32nd {{Annual ACM}}/{{IEEE Symposium}} on {{Logic}} in {{Computer Science}} ({{LICS}})},
  author = {Dal Lago, Ugo and Gavazzo, Francesco and Levy, Paul Blain},
  year = 2017,
  month = jun,
  pages = {1--12},
  publisher = {IEEE},
  address = {Reykjavik, Iceland},
  doi = {10.1109/LICS.2017.8005117},
  urldate = {2026-11-05},
  isbn = {978-1-5090-3018-7},
}

@incollection{fujiiFormalTheoryGraded2016a,
  title = {Towards a {{Formal Theory}} of {{Graded Monads}}},
  booktitle = {Foundations of {{Software Science}} and {{Computation Structures}}},
  author = {Fujii, Soichiro and Katsumata, Shin-ya and Melli{\`e}s, Paul-Andr{\'e}},
  editor = {Jacobs, Bart and L{\"o}ding, Christof},
  year = 2016,
  series = {Lecture {{Notes}} in {{Computer Science}}},
  volume = {9634},
  pages = {513--530},
  publisher = {Springer Berlin Heidelberg},
  address = {Berlin, Heidelberg},
  doi = {10.1007/978-3-662-49630-5_30},
  urldate = {2026-11-12},
  isbn = {978-3-662-49629-9 978-3-662-49630-5},
  langid = {english},
}

@inproceedings{gaboardiCombiningEffectsCoeffects2016,
  title = {Combining Effects and Coeffects via Grading},
  booktitle = {Proceedings of the 21st {{ACM SIGPLAN International Conference}} on {{Functional Programming}}},
  author = {Gaboardi, Marco and Katsumata, Shin-ya and Orchard, Dominic and Breuvart, Flavien and Uustalu, Tarmo},
  year = 2016,
  month = sep,
  pages = {476--489},
  publisher = {ACM},
  address = {Nara Japan},
  doi = {10.1145/2951913.2951939},
  urldate = {2026-06-13},
  isbn = {978-1-4503-4219-3},
  langid = {english},
}

@incollection{gaboardiGradedHoareLogic2021,
  title = {Graded {{Hoare Logic}} and Its {{Categorical Semantics}}},
  booktitle = {Programming {{Languages}} and {{Systems}}},
  author = {Gaboardi, Marco and Katsumata, Shin-ya and Orchard, Dominic and Sato, Tetsuya},
  editor = {Yoshida, Nobuko},
  year = 2021,
  series = {Lecture {{Notes}} in {{Computer Science}}},
  volume = {12648},
  pages = {234--263},
  publisher = {Springer International Publishing},
  address = {Cham},
  doi = {10.1007/978-3-030-72019-3_9},
  urldate = {2026-11-12},
  isbn = {978-3-030-72018-6 978-3-030-72019-3},
  langid = {english},
}

@article{goncharovUnifyingCategoricalView2024,
  title = {A {{Unifying Categorical View}} of {{Nondeterministic Iteration}} and {{Tests}}},
  author = {Goncharov, Sergey and Uustalu, Tarmo},
  editor = {Majumdar, Rupak and Silva, Alexandra},
  year = 2024,
  journal = {LIPIcs, Volume 311, CONCUR 2024},
  volume = {311},
  pages = {25:1-25:22},
  publisher = {Schloss Dagstuhl -- Leibniz-Zentrum f\"ur Informatik},
  issn = {1868-8969},
  doi = {10.4230/lipics.concur.2024.25},
  urldate = {2026-11-12},
  copyright = {Creative Commons Attribution 4.0 International license, info:eu-repo/semantics/openAccess},
  isbn = {9783959773393},
  langid = {english},
}

@incollection{goncharovKleeneMonadsHandling2009a,
  title = {Kleene {{Monads}}: {{Handling Iteration}} in a {{Framework}} of {{Generic Effects}}},
  shorttitle = {Kleene {{Monads}}},
  booktitle = {Algebra and {{Coalgebra}} in {{Computer Science}}},
  author = {Goncharov, Sergey and Schr{\"o}der, Lutz and Mossakowski, Till},
  editor = {Kurz, Alexander and Lenisa, Marina and Tarlecki, Andrzej},
  year = 2009,
  series = {Lecture {{Notes}} in {{Computer Science}}},
  volume = {5728},
  pages = {18--33},
  publisher = {Springer Berlin Heidelberg},
  address = {Berlin, Heidelberg},
  doi = {10.1007/978-3-642-03741-2_3},
  urldate = {2026-11-12},
  isbn = {978-3-642-03740-5 978-3-642-03741-2},
}

@incollection{goncharovShadesIterationElgot2023a,
  title = {Shades of {{Iteration}}: {{From Elgot}} to {{Kleene}}},
  shorttitle = {Shades of {{Iteration}}},
  booktitle = {Recent {{Trends}} in {{Algebraic Development Techniques}}},
  author = {Goncharov, Sergey},
  editor = {Madeira, Alexandre and Martins, Manuel A.},
  year = 2023,
  series = {Lecture {{Notes}} in {{Computer Science}}},
  volume = {13710},
  pages = {100--120},
  publisher = {Springer Nature Switzerland},
  address = {Cham},
  doi = {10.1007/978-3-031-43345-0_5},
  urldate = {2026-11-12},
  isbn = {978-3-031-43344-3 978-3-031-43345-0},
  langid = {english},
}

@article{gordonPolymorphicIterableSequential2021,
  title = {Polymorphic {{Iterable Sequential Effect Systems}}},
  author = {Gordon, Colin S.},
  year = 2021,
  month = mar,
  journal = {ACM Transactions on Programming Languages and Systems},
  volume = {43},
  number = {1},
  pages = {1--79},
  issn = {0164-0925, 1558-4593},
  doi = {10.1145/3450272},
  urldate = {2026-10-23},
  langid = {english},
}

@incollection{hofmannConservativityEqualityReflection1996,
  title = {Conservativity of Equality Reflection over Intensional Type Theory},
  booktitle = {Types for {{Proofs}} and {{Programs}}},
  author = {Hofmann, Martin},
  editor = {Berardi, Stefano and Coppo, Mario},
  year = 1996,
  series = {Lecture {{Notes}} in {{Computer Science}}},
  volume = {1158},
  pages = {153--164},
  publisher = {Springer Berlin Heidelberg},
  address = {Berlin, Heidelberg},
  doi = {10.1007/3-540-61780-9_68},
  urldate = {2026-11-03},
  isbn = {978-3-540-61780-8 978-3-540-70722-6},
}

@book{hofmannExtensionalConstructsIntensional1997,
  title = {Extensional {{Constructs}} in {{Intensional Type Theory}}},
  author = {Hofmann, Martin},
  year = 1997,
  publisher = {Springer London},
  address = {London},
  doi = {10.1007/978-1-4471-0963-1},
  isbn = {9781447109631},
}

@article{igarashiResourceUsageAnalysis2005,
  title = {Resource Usage Analysis},
  author = {Igarashi, Atsushi and Kobayashi, Naoki},
  year = 2005,
  month = mar,
  journal = {ACM Transactions on Programming Languages and Systems},
  volume = {27},
  number = {2},
  pages = {264--313},
  issn = {0164-0925, 1558-4593},
  doi = {10.1145/1057387.1057390},
  urldate = {2026-11-09},
  langid = {english},
}

@article{ivaskovicDataFlowAnalysesEffects2020a,
  title = {Data-{{Flow Analyses}} as {{Effects}} and {{Graded Monads}}},
  author = {Iva{\v s}kovi{\'c}, Andrej and Mycroft, Alan and Orchard, Dominic},
  editor = {Ariola, Zena M.},
  year = 2020,
  journal = {LIPIcs, Volume 167, FSCD 2020},
  volume = {167},
  pages = {15:1-15:23},
  publisher = {Schloss Dagstuhl -- Leibniz-Zentrum f\"ur Informatik},
  issn = {1868-8969},
  doi = {10.4230/lipics.fscd.2020.15},
  urldate = {2026-11-12},
  copyright = {Creative Commons Attribution 3.0 Unported license, info:eu-repo/semantics/openAccess},
  isbn = {9783959771559},
  langid = {english},
}

@article{katsumataFlexiblePresentationsGraded2022a,
  title = {Flexible Presentations of Graded Monads},
  author = {Katsumata, Shin-ya and McDermott, Dylan and Uustalu, Tarmo and Wu, Nicolas},
  year = 2022,
  month = aug,
  journal = {Proceedings of the ACM on Programming Languages},
  volume = {6},
  number = {ICFP},
  pages = {902--930},
  issn = {2475-1421},
  doi = {10.1145/3547654},
  urldate = {2026-11-12},
  langid = {english},
}

@inproceedings{katsumataParametricEffectMonads2014a,
  title = {Parametric Effect Monads and Semantics of Effect Systems},
  booktitle = {Proceedings of the 41st {{ACM SIGPLAN-SIGACT Symposium}} on {{Principles}} of {{Programming Languages}}},
  author = {Katsumata, Shin-ya},
  year = 2014,
  month = jan,
  pages = {633--645},
  publisher = {ACM},
  address = {San Diego California USA},
  doi = {10.1145/2535838.2535846},
  urldate = {2026-11-12},
  isbn = {978-1-4503-2544-8},
  langid = {english},
}

@inproceedings{kiselyovFreerMonadsMore2015,
  title = {Freer Monads, More Extensible Effects},
  booktitle = {Proceedings of the 2015 {{ACM SIGPLAN Symposium}} on {{Haskell}}},
  author = {Kiselyov, Oleg and Ishii, Hiromi},
  year = 2015,
  month = aug,
  pages = {94--105},
  publisher = {ACM},
  address = {Vancouver BC Canada},
  doi = {10.1145/2804302.2804319},
  urldate = {2026-10-27},
  isbn = {978-1-4503-3808-0},
  langid = {english},
}

@article{kokkeProgrammingLanguageFoundations2020,
  title = {Programming Language Foundations in {{Agda}}},
  author = {Kokke, Wen and Siek, Jeremy G. and Wadler, Philip},
  year = 2020,
  month = aug,
  journal = {Science of Computer Programming},
  volume = {194},
  pages = {102440},
  issn = {01676423},
  doi = {10.1016/j.scico.2020.102440},
  urldate = {2026-11-12},
  langid = {english},
}

@inproceedings{koskinenLocalTemporalReasoning2014,
  title = {Local Temporal Reasoning},
  booktitle = {Proceedings of the {{Joint Meeting}} of the {{Twenty-Third EACSL Annual Conference}} on {{Computer Science Logic}} ({{CSL}}) and the {{Twenty-Ninth Annual ACM}}/{{IEEE Symposium}} on {{Logic}} in {{Computer Science}} ({{LICS}})},
  author = {Koskinen, Eric and Terauchi, Tachio},
  year = 2014,
  month = jul,
  pages = {1--10},
  publisher = {ACM},
  address = {Vienna Austria},
  doi = {10.1145/2603088.2603138},
  urldate = {2026-11-12},
  isbn = {978-1-4503-2886-9},
  langid = {english},
}

@article{kozenCompletenessTheoremKleene1994a,
  title = {A {{Completeness Theorem}} for {{Kleene Algebras}} and the {{Algebra}} of {{Regular Events}}},
  author = {Kozen, D.},
  year = 1994,
  month = may,
  journal = {Information and Computation},
  volume = {110},
  number = {2},
  pages = {366--390},
  issn = {08905401},
  doi = {10.1006/inco.1994.1037},
  urldate = {2026-11-12},
  langid = {english},
}

@techreport{kozenHoareLogicKleene1999,
  title = {On {{Hoare Logic}}, {{Kleene Algebra}}, and {{Types}}},
  author = {Kozen, Dexter},
  year = 1999,
  month = jul,
  number = {TR99-1760},
  eprint = {1813/7414},
  eprinttype = {hdl},
  institution = {Cornell University},
}

@article{kozenHoareLogicKleene2000,
  title = {On {{Hoare}} Logic and {{Kleene}} Algebra with Tests},
  author = {Kozen, Dexter},
  year = 2000,
  month = jul,
  journal = {ACM Transactions on Computational Logic},
  volume = {1},
  number = {1},
  pages = {60--76},
  publisher = {Association for Computing Machinery (ACM)},
  issn = {1557-945X},
  doi = {10.1145/343369.343378},
}

@techreport{kozenTypedKleeneAlgebra1998,
  title = {Typed {{Kleene Algebra}}},
  author = {Kozen, Dexter},
  year = 1998,
  month = mar,
  number = {TR98-1669},
  institution = {Cornell University},
}

@inproceedings{lucassenPolymorphicEffectSystems1988,
  title = {Polymorphic Effect Systems},
  booktitle = {Proceedings of the 15th {{ACM SIGPLAN-SIGACT}} Symposium on {{Principles}} of Programming Languages  - {{POPL}} '88},
  author = {Lucassen, J. M. and Gifford, D. K.},
  year = 1988,
  pages = {47--57},
  publisher = {ACM Press},
  address = {San Diego, California, United States},
  doi = {10.1145/73560.73564},
  urldate = {2026-11-05},
  copyright = {https://www.acm.org/publications/policies/copyright\_policy\#Background},
  isbn = {978-0-89791-252-5},
  langid = {english},
}

@article{maillardDijkstraMonadsAll2019,
  title = {Dijkstra Monads for All},
  author = {Maillard, Kenji and Ahman, Danel and Atkey, Robert and Mart{\'i}nez, Guido and Hri{\c t}cu, C{\u a}t{\u a}lin and Rivas, Exequiel and Tanter, {\'E}ric},
  year = 2019,
  month = jul,
  journal = {Proceedings of the ACM on Programming Languages},
  volume = {3},
  number = {ICFP},
  pages = {1--29},
  issn = {2475-1421},
  doi = {10.1145/3341708},
  urldate = {2026-11-12},
  langid = {english},
}

@inproceedings{marinoGenericTypeandeffectSystem2009,
  title = {A Generic Type-and-Effect System},
  booktitle = {Proceedings of the 4th International Workshop on {{Types}} in Language Design and Implementation},
  author = {Marino, Daniel and Millstein, Todd},
  year = 2009,
  month = jan,
  pages = {39--50},
  publisher = {ACM},
  address = {Savannah GA USA},
  doi = {10.1145/1481861.1481868},
  urldate = {2026-11-12},
  isbn = {978-1-60558-420-1},
  langid = {english},
}

@incollection{mcdermottFlexiblyGradedMonads2022,
  title = {Flexibly {{Graded Monads}} and {{Graded Algebras}}},
  booktitle = {Mathematics of {{Program Construction}}},
  author = {McDermott, Dylan and Uustalu, Tarmo},
  editor = {Komendantskaya, Ekaterina},
  year = 2022,
  series = {Lecture {{Notes}} in {{Computer Science}}},
  volume = {13544},
  pages = {102--128},
  publisher = {Springer International Publishing},
  address = {Cham},
  doi = {10.1007/978-3-031-16912-0_4},
  urldate = {2026-11-12},
  isbn = {978-3-031-16911-3 978-3-031-16912-0},
  langid = {english},
}

@article{moggiNotionsComputationMonads1991a,
  title = {Notions of Computation and Monads},
  author = {Moggi, Eugenio},
  year = 1991,
  month = jul,
  journal = {Information and Computation},
  volume = {93},
  number = {1},
  pages = {55--92},
  issn = {08905401},
  doi = {10.1016/0890-5401(91)90052-4},
  urldate = {2026-11-12},
  copyright = {https://www.elsevier.com/tdm/userlicense/1.0/},
  langid = {english},
}

@incollection{demouraLean4Theorem2021,
  title = {The {{Lean}} 4 {{Theorem Prover}} and {{Programming Language}}},
  booktitle = {Automated {{Deduction}} -- {{CADE}} 28},
  author = {{de Moura}, Leonardo and Ullrich, Sebastian},
  editor = {Platzer, Andr{\'e} and Sutcliffe, Geoff},
  year = 2021,
  series = {Lecture {{Notes}} in {{Computer Science}}},
  volume = {12699},
  pages = {625--635},
  publisher = {Springer International Publishing},
  address = {Cham},
  doi = {10.1007/978-3-030-79876-5_37},
  urldate = {2026-11-12},
  isbn = {978-3-030-79875-8 978-3-030-79876-5},
  langid = {english},
}

@incollection{mycroftEffectSystemsRevisited2016a,
  title = {Effect {{Systems Revisited}}---{{Control-Flow Algebra}} and {{Semantics}}},
  booktitle = {Semantics, {{Logics}}, and {{Calculi}}},
  author = {Mycroft, Alan and Orchard, Dominic and Petricek, Tomas},
  editor = {Probst, Christian W. and Hankin, Chris and Hansen, Ren{\'e} Rydhof},
  year = 2016,
  series = {Lecture {{Notes}} in {{Computer Science}}},
  volume = {9560},
  pages = {1--32},
  publisher = {Springer International Publishing},
  address = {Cham},
  doi = {10.1007/978-3-319-27810-0_1},
  urldate = {2026-11-12},
  isbn = {978-3-319-27809-4 978-3-319-27810-0},
}

@phdthesis{norellPracticalProgrammingLanguage2007,
  title = {Towards a Practical Programming Language Based on Dependent Type Theory},
  author = {Norell, Ulf},
  year = 2007,
  school = {Chalmers University of Technology},
}

@inproceedings{orchardEffectsSessionsSessions2016a,
  title = {Effects as Sessions, Sessions as Effects},
  booktitle = {Proceedings of the 43rd {{Annual ACM SIGPLAN-SIGACT Symposium}} on {{Principles}} of {{Programming Languages}}},
  author = {Orchard, Dominic and Yoshida, Nobuko},
  year = 2016,
  month = jan,
  pages = {568--581},
  publisher = {ACM},
  address = {St. Petersburg FL USA},
  doi = {10.1145/2837614.2837634},
  urldate = {2026-11-12},
  isbn = {978-1-4503-3549-2},
  langid = {english},
}

@article{orchardQuantitativeProgramReasoning2019,
  title = {Quantitative Program Reasoning with Graded Modal Types},
  author = {Orchard, Dominic and Liepelt, Vilem-Benjamin and Eades Iii, Harley},
  year = 2019,
  month = jul,
  journal = {Proceedings of the ACM on Programming Languages},
  volume = {3},
  number = {ICFP},
  pages = {1--30},
  issn = {2475-1421},
  doi = {10.1145/3341714},
  urldate = {2026-11-11},
  langid = {english},
}

@article{orchardUnifyingGradedParameterised2020a,
  title = {Unifying Graded and Parameterised Monads},
  author = {Orchard, Dominic and Wadler, Philip and Eades, Harley},
  year = 2020,
  month = may,
  journal = {Electronic Proceedings in Theoretical Computer Science},
  volume = {317},
  pages = {18--38},
  issn = {2075-2180},
  doi = {10.4204/eptcs.317.2},
  urldate = {2026-11-12},
  langid = {english},
}

@article{plotkinComputationalEffectsOperations2004,
  title = {Computational {{Effects}} and {{Operations}}: {{An Overview}}},
  author = {Plotkin, Gordon and Power, John},
  year = 2004,
  month = oct,
  journal = {Electronic Notes in Theoretical Computer Science},
  volume = {73},
  pages = {149--163},
  publisher = {Elsevier BV},
  issn = {1571-0661},
  doi = {10.1016/j.entcs.2004.08.008},
}

@incollection{plotkinHandlersAlgebraicEffects2009,
  title = {Handlers of {{Algebraic Effects}}},
  booktitle = {Programming {{Languages}} and {{Systems}}},
  author = {Plotkin, Gordon and Pretnar, Matija},
  editor = {Castagna, Giuseppe},
  year = 2009,
  series = {Lecture {{Notes}} in {{Computer Science}}},
  volume = {5502},
  pages = {80--94},
  publisher = {Springer Berlin Heidelberg},
  address = {Berlin, Heidelberg},
  doi = {10.1007/978-3-642-00590-9_7},
  urldate = {2026-11-12},
  copyright = {http://www.springer.com/tdm},
  isbn = {978-3-642-00589-3 978-3-642-00590-9},
}

@article{plotkinLCFConsideredProgramming1977,
  title = {{{LCF}} Considered as a Programming Language},
  author = {Plotkin, G.D.},
  year = 1977,
  month = dec,
  journal = {Theoretical Computer Science},
  volume = {5},
  number = {3},
  pages = {223--255},
  issn = {03043975},
  doi = {10.1016/0304-3975(77)90044-5},
  urldate = {2026-11-12},
  copyright = {https://www.elsevier.com/tdm/userlicense/1.0/},
  langid = {english},
}

@article{pousUntypingTypedAlgebras2012,
  title = {Untyping {{Typed Algebras}} and {{Colouring Cyclic Linear Logic}}},
  author = {Pous, Damien},
  year = 2012,
  articleno = {13},
  month = jun,
  journal = {Logical Methods in Computer Science},
  volume = {8},
  number = {2},
  issn = {1860-5974},
  doi = {10.2168/lmcs-8(2:13)2012},
  urldate = {2026-11-12},
  copyright = {https://arxiv.org/licenses/nonexclusive-distrib/1.0},
  langid = {english},
}

@article{sanadaCategoryGradedAlgebraicTheories2023,
  title = {Category-{{Graded Algebraic Theories}} and {{Effect Handlers}}},
  author = {Sanada, Takahiro},
  year = 2023,
  month = feb,
  journal = {Electronic Notes in Theoretical Informatics and Computer Science},
  volume = {1},
  issn = {2969-2431},
  doi = {10.46298/entics.10491},
  urldate = {2026-11-09},
  articleno = {10491},
  copyright = {https://creativecommons.org/licenses/by/4.0},
  langid = {english},
}

@article{sekiyamaAlgebraicTemporalEffects2025,
  title = {Algebraic {{Temporal Effects}}: {{Temporal Verification}} of {{Recursively Typed Higher-Order Programs}}},
  shorttitle = {Algebraic {{Temporal Effects}}},
  author = {Sekiyama, Taro and Unno, Hiroshi},
  year = 2025,
  month = jan,
  journal = {Proceedings of the ACM on Programming Languages},
  volume = {9},
  number = {POPL},
  pages = {2306--2336},
  issn = {2475-1421},
  doi = {10.1145/3704914},
  urldate = {2026-09-18},
  langid = {english},
}

@article{skalkaTypesTraceEffects2008,
  title = {Types and Trace Effects of Higher Order Programs},
  author = {Skalka, Christian and Smith, Scott and Van Horn, David},
  year = 2008,
  month = mar,
  journal = {Journal of Functional Programming},
  volume = {18},
  number = {2},
  pages = {179--249},
  issn = {0956-7968, 1469-7653},
  doi = {10.1017/S0956796807006466},
  urldate = {2026-10-27},
  copyright = {https://www.cambridge.org/core/terms},
  langid = {english},
}

@article{smolkaGuardedKleeneAlgebra2020a,
  title = {Guarded {{Kleene}} Algebra with Tests: Verification of Uninterpreted Programs in Nearly Linear Time},
  shorttitle = {Guarded {{Kleene}} Algebra with Tests},
  author = {Smolka, Steffen and Foster, Nate and Hsu, Justin and Kapp{\'e}, Tobias and Kozen, Dexter and Silva, Alexandra},
  year = 2020,
  month = jan,
  journal = {Proceedings of the ACM on Programming Languages},
  volume = {4},
  number = {POPL},
  pages = {1--28},
  issn = {2475-1421},
  doi = {10.1145/3371129},
  urldate = {2026-11-12},
  langid = {english},
}

@incollection{suenagaTypeBasedDeadlockFreedomVerification2008,
  title = {Type-{{Based Deadlock-Freedom Verification}} for {{Non-Block-Structured Lock Primitives}} and {{Mutable References}}},
  booktitle = {Programming {{Languages}} and {{Systems}}},
  author = {Suenaga, Kohei},
  editor = {Ramalingam, G.},
  year = 2008,
  series = {Lecture {{Notes}} in {{Computer Science}}},
  volume = {5356},
  pages = {155--170},
  publisher = {Springer Berlin Heidelberg},
  address = {Berlin, Heidelberg},
  doi = {10.1007/978-3-540-89330-1_12},
  urldate = {2026-11-12},
  isbn = {978-3-540-89329-5 978-3-540-89330-1},
}

@inproceedings{tateSequentialSemanticsProducer2013,
  title = {The Sequential Semantics of Producer Effect Systems},
  booktitle = {Proceedings of the 40th Annual {{ACM SIGPLAN-SIGACT}} Symposium on {{Principles}} of Programming Languages},
  author = {Tate, Ross},
  year = 2013,
  month = jan,
  pages = {15--26},
  publisher = {ACM},
  address = {Rome Italy},
  doi = {10.1145/2429069.2429074},
  urldate = {2026-11-12},
  isbn = {978-1-4503-1832-7},
  langid = {english},
}

@article{wadlerMarriageEffectsMonads2003,
  title = {The Marriage of Effects and Monads},
  author = {Wadler, Philip and Thiemann, Peter},
  year = 2003,
  month = jan,
  journal = {ACM Transactions on Computational Logic},
  volume = {4},
  number = {1},
  pages = {1--32},
  issn = {1529-3785, 1557-945X},
  doi = {10.1145/601775.601776},
  urldate = {2026-11-12},
  langid = {english},
}

@article{wrightSyntacticApproachType1994,
  title = {A {{Syntactic Approach}} to {{Type Soundness}}},
  author = {Wright, A.K. and Felleisen, M.},
  year = 1994,
  month = nov,
  journal = {Information and Computation},
  volume = {115},
  number = {1},
  pages = {38--94},
  issn = {08905401},
  doi = {10.1006/inco.1994.1093},
  urldate = {2026-11-12},
  copyright = {https://www.elsevier.com/tdm/userlicense/1.0/},
  langid = {english},
}

@article{xiaInteractionTreesRepresenting2020,
  title = {Interaction Trees: Representing Recursive and Impure Programs in {{Coq}}},
  shorttitle = {Interaction Trees},
  author = {Xia, Li-yao and Zakowski, Yannick and He, Paul and Hur, Chung-Kil and Malecha, Gregory and Pierce, Benjamin C. and Zdancewic, Steve},
  year = 2020,
  month = jan,
  journal = {Proceedings of the ACM on Programming Languages},
  volume = {4},
  number = {POPL},
  pages = {1--32},
  issn = {2475-1421},
  doi = {10.1145/3371119},
  urldate = {2026-10-27},
  langid = {english},
}

\newpage
\appendix
\crefalias{section}{appendix}

\section{Monadic PCF}
\label{app:mpcf}
\label{app:gpcf}

Monadic PCF, \mpcf{}, is \gpcf{} with its grades removed (\Cref{sec:sound-erasure}). Its syntax is given in \Cref{fig:mpcf}. Its interpretation of types has $\free$ in place of $\free^{\EE}$. In particular, $\interp{}\, (\mon{}\, \tau) \equiv \free\, (\bullet \vdash \mon{}\, \tau)$. Its step function is that of \gpcf{} (\Cref{fig:gpcf-step}) without the two cases for coercion and with the bind of $\free$ in the congruence for $\kw{bnd}$. It runs for $n$ steps as in \Cref{def:run}. Its values are $\kw{lit}\, n$, $\kw{lam}\, N$, and $\kw{ret}\, N$. Progress and type soundness hold as for \gpcf{} (\Cref{lem:gpcf-progress,thm:gpcf-typesound}).

\begin{figure}[t]
\[
\begin{array}[t]{@{}l@{}}
  \Sf{data}\, \Sf{Ty} : \SET\, \Sf{where} \\[-2pt]
  \begin{array}{@{\hspace{5pt}}l@{\, \mathbin{:}\, }l@{}}
    \Sf{nat} & \Sf{Ty} \\
    \Rightarrow & \Sf{Ty} \rightarrow \Sf{Ty} \rightarrow \Sf{Ty} \\
    \mon{} & \Sf{Ty} \rightarrow \Sf{Ty}
  \end{array} \\ \noalign{\vskip 8pt}
  \Sf{data}\ {\ni}\, : \Sf{List}\, \Sf{Ty} \rightarrow \Sf{Ty} \rightarrow \SET\, \Sf{where}\\[-2pt]
  \begin{array}{@{\hspace{5pt}}l@{\, \mathbin{:}\, }l@{}}
    \Sf{here} & \Gamma \triangleright \tau \ni \tau \\
    \Sf{there} & \Gamma \ni \tau \rightarrow \Gamma \triangleright \sigma \ni \tau
  \end{array}
\end{array}
\qquad\qquad
\begin{array}[t]{@{}l@{}}
  \kw{data}\ {\vdash}\, : \kw{List}\, \kw{Ty} \rightarrow \kw{Ty} \rightarrow \SET\, \kw{where}\\[-2pt]
  \begin{array}{@{\hspace{5pt}}l@{\, \mathbin{:}\, }l@{}}
    \kw{var} & \Gamma \ni \tau \rightarrow \Gamma \vdash \tau \\
    \kw{lit} & \NN \rightarrow \Gamma \vdash \kw{nat} \\
    \kw{succ} & \Gamma \vdash \kw{nat} \rightarrow \Gamma \vdash \kw{nat} \\
    \kw{pred} & \Gamma \vdash \kw{nat} \rightarrow \Gamma \vdash \kw{nat} \\
    \kw{ifz} & \Gamma \vdash \kw{nat} \rightarrow \Gamma \vdash \tau \rightarrow \Gamma \vdash \tau \rightarrow \Gamma \vdash \tau \\
    \kw{lam} & \Gamma \triangleright \tau \vdash \sigma \rightarrow \Gamma \vdash (\tau \Rightarrow \sigma) \\
    \kw{app} & \Gamma \vdash (\tau \Rightarrow \sigma) \rightarrow \Gamma \vdash \tau \rightarrow \Gamma \vdash \sigma \\
    \kw{op} & (o : \kw{O}) \rightarrow \Gamma \vdash \kw{nat} \rightarrow \Gamma \vdash \mon{}\, \kw{nat} \\
    \kw{ret} & \Gamma \vdash \tau \rightarrow \Gamma \vdash \mon{}\, \tau \\
    \kw{bnd} & \Gamma \vdash \mon{}\, \tau \rightarrow \Gamma \triangleright \tau \vdash \mon{}\, \sigma \rightarrow \Gamma \vdash \mon{}\, \sigma \\
    \kw{fix} & \Gamma \triangleright \mon{}\, \tau \vdash \mon{}\, \tau \rightarrow \Gamma \vdash \mon{}\, \tau
  \end{array}
\end{array}
\]
\caption{Intrinsically typed syntax of monadic PCF, \mpcf{}.}
\label{fig:mpcf}
\end{figure}

Erasure (\Cref{sec:sound-erasure}) maps each constructor of \gpcf{} to its counterpart in \mpcf{} and removes coercions:
\begin{gather*}
  \erase{\kw{var}\, x} \equiv \kw{var}\, \erase{x} \qquad \erase{\kw{lit}\, n} \equiv \kw{lit}\, n \qquad \erase{\kw{succ}\, M} \equiv \kw{succ}\, \erase{M} \qquad \erase{\kw{pred}\, M} \equiv \kw{pred}\, \erase{M} \\
  \erase{\kw{ifz}\, M\, N\, P} \equiv \kw{ifz}\, \erase{M}\, \erase{N}\, \erase{P} \qquad \erase{\kw{lam}\, M} \equiv \kw{lam}\, \erase{M} \qquad \erase{\kw{app}\, M\, N} \equiv \kw{app}\, \erase{M}\, \erase{N} \\
  \erase{\kw{op}\, o\, M} \equiv \kw{op}\, o\, \erase{M} \qquad \erase{\kw{ret}\, M} \equiv \kw{ret}\, \erase{M} \qquad \erase{\kw{bnd}\, M\, N} \equiv \kw{bnd}\, \erase{M}\, \erase{N} \\
  \erase{\kw{fix}\, M} \equiv \kw{fix}\, \erase{M} \qquad \erase{\kw{coe}\, p\, M} \equiv \erase{M}
\end{gather*}
where $\erase{x} : \erase{\Gamma} \ni \erase{\tau}$ is the erasure of a variable $x : \Gamma \ni \tau$, which keeps its position.

\section{Grade Quantification}
\label{app:poly}

We extend \gpcf{} to \pgpcf{} with universal and existential quantification over the grades of a given type $\kappa_1 \gto \kappa_2$. A quantified type binds its grade by higher-order abstract syntax in the metatheory rather than by explicit grade variables. We write $\forall \alpha.\, \tau$ and $\exists \alpha.\, \tau$ for $\forall\, (\lam{\alpha} \tau)$ and $\exists\, (\lam{\alpha} \tau)$. The additions to the syntax and to $\kw{step}$ are given in \Cref{fig:pgpcf}.

\begin{figure}[t]
\[
\begin{array}[t]{@{}l@{}}
  \Sf{data}\, \Sf{Ty} : \SET\, \Sf{where} \\[-2pt]
  \begin{array}{@{\hspace{5pt}}l@{\, \mathbin{:}\, }l@{}}
    \forall,\, \exists & ((\kappa_1 \gto \kappa_2) \rightarrow \Sf{Ty}) \rightarrow \Sf{Ty}
  \end{array} \\ \noalign{\vskip 8pt}
  \kw{data}\ {\vdash}\, : \kw{List}\, \kw{Ty} \rightarrow \kw{Ty} \rightarrow \SET\, \kw{where}\\[-2pt]
  \begin{array}{@{\hspace{5pt}}l@{\, \mathbin{:}\, }l@{}}
    \kw{gen} & ((e : \kappa_1 \gto \kappa_2) \rightarrow \Gamma \vdash A\, e) \rightarrow \Gamma \vdash \forall\, A \\
    \kw{inst} & \Gamma \vdash \forall\, A \rightarrow (e : \kappa_1 \gto \kappa_2) \rightarrow \Gamma \vdash A\, e \\
    \kw{pack} & (e : \kappa_1 \gto \kappa_2) \rightarrow \Gamma \vdash A\, e \rightarrow \Gamma \vdash \exists\, A \\
    \kw{unpack} & \Gamma \vdash \exists\, A \rightarrow ((e : \kappa_1 \gto \kappa_2) \rightarrow \Gamma \triangleright A\, e \vdash \sigma) \rightarrow \Gamma \vdash \sigma
  \end{array} \\ \noalign{\vskip 8pt}
  \begin{array}{@{}l@{\, \mathbin{\equiv}\, }l@{}}
    \kw{step}\, (\kw{gen}\, M) & \kw{nothing} \\
    \kw{step}\, (\kw{pack}\, e\, M) & \kw{nothing}
  \end{array} \\ \noalign{\vskip 8pt}
  \begin{array}{@{}l@{\, \mathbin{\equiv}\, }l@{}}
    \kw{step}\, (\kw{inst}\, (\kw{gen}\, M)\, e) & \kw{spure}\, (M\, e) \\
    \kw{step}\, (\kw{unpack}\, (\kw{pack}\, e\, M)\, N) & \kw{spure}\, (N\, e)[M]
  \end{array} \\ \noalign{\vskip 8pt}
  \begin{array}{@{}l@{\, \mathbin{\equiv}\, }l@{}}
    \kw{step}\, (\kw{inst}\, M\, e) & \kw{cong}\, (\lam{M'} \kw{inst}\, M'\, e)\, (\kw{step}\, M) \\
    \kw{step}\, (\kw{unpack}\, M\, N) & \kw{cong}\, (\lam{M'} \kw{unpack}\, M'\, N)\, (\kw{step}\, M)
  \end{array}
\end{array}
\]
\caption{Grade quantification, \pgpcf{}: the additions to the syntax and to $\kw{step}$ of \gpcf{}.}
\label{fig:pgpcf}
\end{figure}

Quantified types are not monadic. A term of quantified type therefore steps to a plain term of the same type:
  \[ \CI\, (\forall\, A) \equiv \bullet \vdash \forall\, A \qquad \CI\, (\exists\, A) \equiv \bullet \vdash \exists\, A \]
and $\pure^{\interp{}}$ is the identity at both. There are only two new reductions. Instantiating a generalization applies it to the grade, while unpacking a package substitutes its contents. The remaining new cases are congruences. They use $\kw{cong}$ (\Cref{fig:gpcf-step}), since the quantified subterm is not monadic. With $\kw{gen}\, M$ and $\kw{pack}\, e\, M$ added to the values of \gpcf{}, progress (\Cref{lem:gpcf-progress}) extends as before. As \pgpcf{} has no erasure to \mpcf{}, \Cref{thm:grade-sound} does not apply. Its grades bound only its graded runs.

\begin{theorem}[Bound on Graded Runs of \pgpcf{}] \label{thm:pgpcf-sound}
  Let $M : (\bullet \vdash \mon[\kappa_1 \gto \kappa_2]{e}\, \tau)$ be a term of \pgpcf{}. For all $n$ and every trace $(w,\, \langle e', L \rangle) \in \kw{Tr}\, \erase{\interp[n]{}\, M}$, the word $w$ composes from $\kappa_1$ with $\kw{gr}\, w \cdot e' \le e$. If $L$ is a value, then $\kw{gr}\, w \le e$.
\end{theorem}
\begin{proof}
  The new cases of $\kw{step}$ keep it a grade-preserving step function for $\kw{Graded}$ (\Cref{def:grade-step}). A value at monadic type is still $\kw{ret}\, N$ under some coercions, whose grade lies above $1$. The theorem is \Cref{cor:grade-step}.
\end{proof}

\section{Effectful PCF}
\label{app:eff}

\begin{figure}[t]
\[
\begin{array}[t]{@{}l@{}}
  \Sf{data}\, \Sf{Ty} : \SET\, \Sf{where} \\[-2pt]
  \begin{array}{@{\hspace{5pt}}l@{\, \mathbin{:}\, }l@{}}
    \Sf{nat} & \Sf{Ty} \\
    \Rightarrow & \Sf{Ty} \rightarrow (\kappa_1 \gto \kappa_2) \rightarrow \Sf{Ty} \rightarrow \Sf{Ty}
  \end{array} \\ \noalign{\vskip 8pt}
  \Sf{data}\ {\ni}\, : \Sf{List}\, \Sf{Ty} \rightarrow \Sf{Ty} \rightarrow \SET\, \Sf{where}\\[-2pt]
  \begin{array}{@{\hspace{5pt}}l@{\, \mathbin{:}\, }l@{}}
    \Sf{here} & \Gamma \triangleright \tau \ni \tau \\
    \Sf{there} & \Gamma \ni \tau \rightarrow \Gamma \triangleright \sigma \ni \tau
  \end{array}
\end{array}
\hspace{8pt}
\begin{array}[t]{@{}l@{}}
  \kw{data}\ {\vdash}\, : \kw{List}\, \kw{Ty} \rightarrow \kw{Ty} \rightarrow (\kappa_1 \gto \kappa_2) \rightarrow \SET\, \kw{where}\\[-2pt]
  \begin{array}{@{\hspace{5pt}}l@{\, \mathbin{:}\, }l@{}}
    \kw{var} & \Gamma \ni \tau \rightarrow \Gamma \vdash \tau \mathbin{!} 1 \\
    \kw{lit} & \NN \rightarrow \Gamma \vdash \kw{nat} \mathbin{!} 1 \\
    \kw{succ} & \Gamma \vdash \kw{nat} \mathbin{!} e \rightarrow \Gamma \vdash \kw{nat} \mathbin{!} e \\
    \kw{pred} & \Gamma \vdash \kw{nat} \mathbin{!} e \rightarrow \Gamma \vdash \kw{nat} \mathbin{!} e \\
    \kw{ifz} & \Gamma \vdash \kw{nat} \mathbin{!} e_1 \rightarrow \Gamma \vdash \tau \mathbin{!} e_2 \rightarrow \Gamma \vdash \tau \mathbin{!} e_2 \rightarrow \Gamma \vdash \tau \mathbin{!} e_1 \cdot e_2 \\
    \kw{lam} & \Gamma \triangleright \tau \vdash \sigma \mathbin{!} e \rightarrow \Gamma \vdash \tau \Rightarrow^{e} \sigma \mathbin{!} 1 \\
    \kw{app} & \Gamma \vdash \tau \Rightarrow^{e} \sigma \mathbin{!} e_1 \rightarrow \Gamma \vdash \tau \mathbin{!} e_2 \rightarrow \Gamma \vdash \sigma \mathbin{!} e_1 \cdot e_2 \cdot e \\
    \kw{op} & (o : \kw{O}) \rightarrow \Gamma \vdash \kw{nat} \mathbin{!} e \rightarrow \Gamma \vdash \kw{nat} \mathbin{!} e \cdot \kw{gr}\, o \\
    \kw{fix} & \Gamma \triangleright (\tau \Rightarrow^{e} \sigma) \triangleright \tau \vdash \sigma \mathbin{!} e \rightarrow \Gamma \vdash \tau \Rightarrow^{e} \sigma \mathbin{!} 1 \\
    \kw{coe} & e_1 \leq e_2 \rightarrow \Gamma \vdash \tau \mathbin{!} e_1 \rightarrow \Gamma \vdash \tau \mathbin{!} e_2
  \end{array}
\end{array}
\]
\caption{Intrinsically typed syntax of effectful PCF, \epcf{}.}
\label{fig:epcf}
\end{figure}

The syntax of \epcf{} is given in \Cref{fig:epcf}. Substitution only ever replaces a variable by a value without coercions. Both have effect $1$, so substitution preserves effects. Each occurrence of a variable may have the unit effect at a different type, so the substituted term must have effect $1_\kappa$ at every $\kappa$, as $\kw{lit}\, n$, $\kw{lam}\, M$, and $\kw{fix}\, M$ do. Substitution therefore has the type $(\Gamma \triangleright \tau \vdash \sigma \mathbin{!} e) \rightarrow (\fa{\{\kappa\}} \Gamma \vdash \tau \mathbin{!} 1_\kappa) \rightarrow (\Gamma \vdash \sigma \mathbin{!} e)$. We omit $\kw{bnd}$, as sequencing is just application in a call-by-value type theory. We write $\kw{bnd}\, M\, N$ for $\kw{app}\, (\kw{lam}\, N)\, M$. Recursive functions, $\kw{fix}\, M$, are values whose body may refer to both the function and its argument. In the type of $\kw{step}$, $\bullet \vdash \tau \mathbin{!} \aop$ is the $\EE$-graded type (\Cref{def:gradedtype}) of closed terms of type $\tau$ graded by their effects. Its coercion is $\kw{coe}$. The definition of $\kw{step}$ is given in \Cref{fig:epcf-step}.

\begin{figure}[t]
\begin{subfigure}[t]{0.56\textwidth}
\(\begin{array}[t]{@{}l@{}}
  \kw{step} : (\bullet \vdash \tau \mathbin{!} e) \rightarrow \kw{Maybe}\, (\free[e]^{\EE}\, (\bullet \vdash \tau \mathbin{!} \aop)) \\[-2pt]
  \begin{array}{@{}l@{\, \mathbin{\equiv}\, }l@{}}
    \kw{step}\, (\kw{lit}\, n)  & \kw{nothing} \\
    \kw{step}\, (\kw{lam}\, M)  & \kw{nothing} \\
    \kw{step}\, (\kw{fix}\, M)  & \kw{nothing}
  \end{array} \\ \noalign{\vskip 8pt}
  \begin{array}{@{}l@{\, \mathbin{\equiv}\, }l@{}}
    \kw{step}\, (\kw{succ}\, (\kw{lit}\, n)) & \kw{spure}\, (\kw{lit}\, (n+1)) \\
    \kw{step}\, (\kw{pred}\, (\kw{lit}\, n)) & \kw{spure}\, (\kw{lit}\, (n-1)) \\
    \kw{step}\, (\kw{ifz}\, (\kw{lit}\, 0)\, M\, N) & \kw{spure}\, M \\
    \kw{step}\, (\kw{ifz}\, (\kw{lit}\, (n{+}1))\, M\, N) & \kw{spure}\, N \\
    \kw{step}\, (\kw{app}\, (\kw{lam}\, M)\, V) & \kw{spure}\, M[V] \\
    \kw{step}\, (\kw{app}\, (\kw{fix}\, M)\, V) & \kw{spure}\, M[\kw{fix}\, M,\, V] \\
    \kw{step}\, (\kw{op}\, o\, (\kw{lit}\, n)) & \kw{just}\, (\kw{node}\, o\, n\, (\pure \circ \kw{lit}))
  \end{array} \\ \noalign{\vskip 8pt}
  \begin{array}{@{}l@{\, \mathbin{\equiv}\, }l@{}}
    \kw{step}\, (\kw{coe}\, p\, M) & \kw{coerce}_p \fmap \kw{step}\, M \\
    \kw{step}\, (F[\kw{coe}\, p\, M]) & \kw{coerce}_{F\, p} \fmap \kw{step}\, (F[M])
  \end{array} \\ \noalign{\vskip 8pt}
  \begin{array}{@{}l@{\, \mathbin{\equiv}\, }l@{}}
    \kw{step}\, (\kw{succ}\, M) & \kw{cong}\, \kw{succ}\, (\kw{step}\, M) \\
    \kw{step}\, (\kw{pred}\, M) & \kw{cong}\, \kw{pred}\, (\kw{step}\, M) \\
    \kw{step}\, (\kw{ifz}\, M\, N\, P) & \kw{cong}\, (\lam{M'} \kw{ifz}\, M'\, N\, P)\, (\kw{step}\, M) \\
    \kw{step}\, (\kw{app}\, V\, N) & \kw{cong}\, (\lam{N'} \kw{app}\, V\, N')\, (\kw{step}\, N) \\
    \kw{step}\, (\kw{app}\, M\, N) & \kw{cong}\, (\lam{M'} \kw{app}\, M'\, N)\, (\kw{step}\, M) \\
    \kw{step}\, (\kw{op}\, o\, M) & \kw{cong}\, (\kw{op}\, o)\, (\kw{step}\, M)
  \end{array}
\end{array}\)
\caption{\kw{step} function: values, reduction, coercion, and congruence}
\end{subfigure}
\hfill
\begin{subfigure}[t]{0.43\textwidth}
\(\begin{array}[t]{@{}l@{}}
  \kw{spure} \equiv \kw{just} \circ \pure \\ \noalign{\vskip 8pt}
  \kw{cong}\, k\, m \equiv (\lam{t} t \bind (\pure \circ k)) \fmap m \\ \noalign{\vskip 8pt}
  \begin{array}{@{}l@{\, \mathbin{\equiv}\, }l@{\quad}l@{}}
    \kw{step}^{+}\, M & t & \text{if } \kw{step}\, M = \kw{just}\, t \\
    \kw{step}^{+}\, M & \pure\, M & \text{if } \kw{step}\, M = \kw{nothing}
  \end{array}
\end{array}\)
\caption{Helper functions for \kw{step}}
\end{subfigure}
\caption{Monadic small-step operational semantics of \epcf{}. $V$ ranges over $\kw{lit}\, n$, $\kw{lam}\, M$, and $\kw{fix}\, M$. $F$ ranges over the evaluation frames $\kw{succ}\, \square$, $\kw{pred}\, \square$, $\kw{ifz}\, \square\, N\, P$, $\kw{op}\, o\, \square$, $\kw{app}\, \square\, N$, and $\kw{app}\, V\, \square$. We write $F\, p$ for the inequation between the effects of $F[M]$ and $F[\kw{coe}\, p\, M]$ given by $\kw{monoL}$ and $\kw{monoR}$, or $p$ itself for $\kw{succ}\, \square$ and $\kw{pred}\, \square$. $M[\kw{fix}\, M,\, V]$ substitutes both bound variables.}
\label{fig:epcf-step}
\end{figure}

Compared to \gpcf{}, two things simplify. First, there is no interpretation of types and no $\pure^{\interp{}}$, as every term steps to a tree. Second, every congruence case uses a single helper, $\kw{cong}$, which now uses the flexibly graded bind. In \gpcf{}, the helper of the same name (\Cref{fig:gpcf-step}) covers only subterms of non-monadic type, as these carry no grade. The congruence for $\kw{bnd}$ is left to the bind of $\free^{\EE}$. Since every term steps to a tree, a term of any type runs for $n$ steps as in \Cref{def:run}. Preservation is again the type of $\kw{step}$.

Coercion, by contrast, needs more cases than in \gpcf{}. As in \gpcf{}, a coercion takes no step of its own so that erasure matches \vpcf{} step for step. The step of $\kw{coe}\, p\, M$ maps $\kw{coerce}_p$ over the step of $M$. Every subterm under evaluation has an effect, so a coercion needs a case in every evaluation frame $F$, whereas \gpcf{} needed one only under $\kw{bnd}$. The step of $F[\kw{coe}\, p\, M]$ is the step of $F[M]$, coerced. It recurses on a term which is smaller but not a subterm, so $\kw{step}$ is defined by recursion on the size of terms. A reduction therefore only meets values without coercions.

\begin{lemma}[Progress for \epcf{}] \label{lem:epcf-progress}
  For $M : (\bullet \vdash \tau \mathbin{!} e)$, $\kw{step}\, M = \kw{nothing}$ if and only if $M$ is a value, $\kw{lit}\, n$, $\kw{lam}\, N$, or $\kw{fix}\, N$ under any number of coercions.
\end{lemma}
\begin{proof}
  By induction on the size of $M$. The step of $\kw{coe}\, p\, M$ is $\kw{nothing}$ exactly when the step of $M$ is. A term $F[\kw{coe}\, p\, M]$ steps, since $F[M]$ is smaller and is not a value. Any other closed term which is not a value applies an operation or an elimination to its subterms. It steps by a reduction when these are values, whose form their types determine. Otherwise, it steps by congruence.
\end{proof}

Erasing the effects of \epcf{} gives \vpcf{}, an ungraded call-by-value PCF with operations and no coercions. Its types are $\kw{nat}$ and $\tau \Rightarrow \sigma$. Its terms are those of \Cref{fig:epcf} without effects and without $\kw{coe}$. We write $\Gamma \vdash_{\Sf{V}} \tau$ for the type of its terms. Its step function, $\kw{step}_{\Sf{V}}$, is that of \Cref{fig:epcf-step} without the cases for coercion and with $\free$ in place of $\free^{\EE}$. It runs for $n$ steps as in \Cref{def:run}. Erasure maps $\tau \Rightarrow^{e} \sigma$ to $\erase{\tau} \Rightarrow \erase{\sigma}$, each constructor to its counterpart, and $\kw{coe}\, p\, M$ to $\erase{M}$. As it acts constructor by constructor, it commutes with substitution, including the substitution of both bound variables of $\kw{fix}$.

\begin{lemma}[Erasure for \epcf{}] \label{lem:epcf-erase}
  For $M : (\bullet \vdash \tau \mathbin{!} e)$, we have $\erase{\aop} \fmap \kw{step}\, M = \kw{step}_{\Sf{V}}\, \erase{M}$. Moreover, $M$ is a value whenever $\erase{M}$ is.
\end{lemma}
\begin{proof}
  By induction on the size of $M$ as for \Cref{lem:erasureinterp}. On the cases shared with \vpcf{}, the two definitions agree because erasure commutes with substitution and with bind (\Cref{lem:erase-bind}). The step of $\kw{coe}\, p\, M$ is the step of $M$, coerced. Likewise, the step of $F[\kw{coe}\, p\, M]$ is the step of $F[M]$, coerced. Both erase as their uncoerced counterparts, since erasure removes coercions. A term which erases to a value is a value under some coercions, hence a value.
\end{proof}

By the lemma, erasure is an erasure of $\kw{step}$ to $\kw{step}_{\Sf{V}}$ (\Cref{def:step-erase}). As for \gpcf{}, we write $M' \in M^e$ when $M' : (\bullet \vdash \tau' \mathbin{!} e)$ ascribes the effect $e$ to $M : (\bullet \vdash_{\Sf{V}} \tau)$, that is, when $\erase{\tau'} = \tau$ and $\erase{M'} = M$.

\begin{theorem}[Effect Soundness of \epcf{}] \label{thm:epcf-sound}
  Let $M : (\bullet \vdash_{\Sf{V}} \tau)$ and $M' \in M^e$ with $\gr{e}{\kappa_1}{\kappa_2}$. For all $n$ and $(w,\, L) \in \kw{Tr}\, (\interp[n]_{\Sf{V}}\, M)$,
  \begin{itemize}
    \item the word $w$ composes from $\kappa_1$;
    \item a path of $\interp[n]{}\, M'$ with the word $w$ ends at a leaf $L' : (\bullet \vdash \tau' \mathbin{!} e')$ with $\erase{L'} = L$, such that $\kw{gr}\, w \cdot e' \le_{\kappa_1,\kappa_2} e$;
    \item if $L$ is a value, then $\kw{gr}\, w \le_{\kappa_1,\kappa_2} e$.
  \end{itemize}
\end{theorem}
\begin{proof}
  A value is $\kw{lit}\, n$, $\kw{lam}\, N$, or $\kw{fix}\, N$ under some coercions, so its effect lies above $1$. With this condition on values, $\kw{step}$ is a grade-preserving step function (\Cref{def:grade-step}). By \Cref{lem:epcf-erase}, the theorem is \Cref{thm:grade-sound}.
\end{proof}

\section{Running Graded Trees in Other Monads}
\label{sec:sem-other}
\label{app:transfer}

Grade soundness carries over from $\free^{\EE}$ to any monad $\kw{T}$ which can
itself be graded. Suppose $\mathbb{T}$ is a typed flexibly graded monad
(\Cref{def:flexmonad}) which implements each operation at its grade as an algebraic operation
$\kw{op}^{\mathbb{T}}_o : \NN \rightarrow (\NN \rightarrow \mathbb{T}_{e}\, P) \rightarrow \mathbb{T}_{\kw{gr}\, o \cdot e}\, P$.
Its continuation receives a result of the operation and has the same grade for
every result, as the children of a node do. Recursion on trees then defines a
map $\kw{init}^{\mathbb{T}} : \free[e]^{\EE}\, P \rightarrow \mathbb{T}_e\, P$:
\begin{gather*}
  \kw{init}^{\mathbb{T}}\, (\kw{leaf}\, p) \equiv \pure\, p \qquad \kw{init}^{\mathbb{T}}\, (\kw{coerce}_h\, t) \equiv \kw{coerce}_h\, (\kw{init}^{\mathbb{T}}\, t) \\
  \kw{init}^{\mathbb{T}}\, (\kw{node}\, o\, n\, k) \equiv \kw{op}^{\mathbb{T}}_o\, n\, (\lam{m} \kw{init}^{\mathbb{T}}\, (k\, m))
\end{gather*}
For this map to say something about the ungraded run in $\kw{T}$, $\mathbb{T}$
must refine $\kw{T}$.

\begin{definition}[Refinement] \label{def:refine}
  A typed flexibly graded monad $\mathbb{T}$ \emph{refines} a monad $\kw{T}$ if, for each $f : \fa{\{e\}} P\, e \rightarrow A$, there is a map $U_f : \mathbb{T}_e\, P \rightarrow \kw{T}\, A$ which forgets the grades of $\mathbb{T}$. This map must commute with return, coercion, and the operations:
  \begin{gather*}
    U_f\, (\pure\, p) = \pure_{\kw{T}}\, (f\, p) \qquad U_f\, (\kw{coerce}_h\, t) = U_f\, t \qquad U_f\, (\kw{op}^{\mathbb{T}}_o\, n\, k) = \kw{run}^{\kw{T}}_o\, n \bind_{\kw{T}} \lam{m} U_f\, (k\, m)
  \end{gather*}
\end{definition}

For example, our erasure makes $\free^{\EE}$ refine $\free$. Here $\kw{op}^{\free^{\EE}}_o = \kw{node}\, o$ and $U_f = \erase{\aop}_f$. By definition, erasure sends a leaf to a leaf, removes coercions, and sends a node to a node.

In general, running a graded tree and then forgetting its grades agrees with
forgetting its grades and then running it.
\begin{lemma}[Erasure and Running] \label{lem:init-erase}
  If $\mathbb{T}$ refines $\kw{T}$, then $\kw{init}\, \erase{t}_f = U_f\, (\kw{init}^{\mathbb{T}}\, t)$ for every $t : \free[e]^{\EE}\, P$.
\end{lemma}
\begin{proof}
  By induction on $t$.
\end{proof}

The run of a graded tree in $\mathbb{T}$ therefore underlies its ungraded run in
$\kw{T}$. For \gpcf{}, we obtain the following theorem.

\begin{theorem}[Running in Other Monads] \label{thm:transfer}
  If $\mathbb{T}$ refines $\kw{T}$ (\Cref{def:refine}), then for $M' \in M^e$ and all $n$, $\kw{init}\, (\interp[n]_{\Sf{M}}\, M) = U_{\erase{\aop}}\, (\kw{init}^{\mathbb{T}}\, (\interp[n]_{\Sf{G}}\, M'))$. The run of $M$ in $\kw{T}$ therefore underlies an element of $\mathbb{T}_e$.
\end{theorem}
\begin{proof}
  By \Cref{lem:erasureinterp,lem:erase-run,lem:init-erase}.
\end{proof}
With $\kw{T} = \free$ and $\mathbb{T} = \free^{\EE}$, both $\kw{init}$ and $\kw{init}^{\mathbb{T}}$ are the identity. \Cref{thm:transfer} is then \Cref{lem:erase-run} for \gpcf{}.


\end{document}
\endinput